\documentclass[aps,prb,reprint,amsmath,amssymb,superscriptaddress]{revtex4-2}

\usepackage{graphicx}
\usepackage{bm}
\usepackage{physics}
\usepackage{hyperref}
\usepackage{xcolor}

\begin{document}

\title{Non-Hermitian Skin Effect and Scale-Free Localization in a Phase-Modulated  Spin--Orbit Coupled  Su--Schrieffer--Heeger Dissipative Chain }

\author{Avra Banerjee}
\email{avra.pcs@bose.res.in}
\affiliation{S. N. Bose National Centre for Basic Sciences, Block JD, Sector III, Salt Lake, Kolkata 700106, India}

\author{Koustav Roy}
\email{koustav.roy@iitg.ac.in}
\affiliation{Department of Physics, Indian Institute of Technology Guwahati, Guwahati 781039, Assam, India}

\author{Shreya Debnath}
\email{d.shreya@iitg.ac.in}
\affiliation{Department of Physics, Indian Institute of Technology Guwahati, Guwahati 781039, Assam, India}

\author{Saurabh Basu}
\email{saurabh@iitg.ac.in}
\affiliation{Department of Physics, Indian Institute of Technology Guwahati, Guwahati 781039, Assam, India}

\begin{abstract}
We study the spectral topology, symmetry breaking, and real-time dynamics of  one-dimensional spin-orbit-coupled Su--Schrieffer--Heeger chain coupled to an external bath governed by the Lindblad master equation. The bath is modulated via local loss and gain channels that contain a static gauge phase, and an Aubry--Andr\'{e}--Harper phase modulation that map the single-particle damping matrix onto a generalized dimerized quasicrystal with tunable nonreciprocal intracell hoppings. Analyzing complex eigenspectra, finite-size scaling, and covariance evolution reveals an insulator--metal--mixed crossover with increasing quasiperiodic modulation, where the eigenstates evolve from exponential boundary skin modes into a delocalized metallic phase corresponding to collapse of the point-gap spectrum and finally into a scale-free localized mixed regime. Real-time local density propagation following a central excitation directly captures this dynamical crossover from strong left-directed chiral damping to symmetric bidirectional spreading and ultimately to asymmetric attenuated spreading with a weak right-directed bias.
\end{abstract}

\maketitle

\section{Introduction}

Environmental coupling fundamentally reshapes the spectral, topological, and transport properties of quantum matter~\cite{breuer2002theory,ashida2020nonhermitian,bergholtz2021exceptional, roy_open1} by replacing closed unitary evolution with dissipative density-matrix dynamics governed by the Gorini-Kossakowski-Sudarshan-Lindblad  master equation (commonly referred to as just the Lindblad master equation)~\cite{lindblad1976generators,gorini1976completely,kraus2008preparation}. Since solving the full Liouvillian superoperator in an exponentially large operator space is analytically and numerically demanding, projecting onto a conditional no-jump evolution or single-particle correlation sector maps dynamics in presence of an environment to tractable effective non-Hermitian Hamiltonians. This non-Hermitian framework has uncovered rich dissipative phenomena across photonics, acoustics, and ultracold atoms~\cite{hatano1997vortex,shen2018topological,gong2018topological,kawabata2019symmetry,michishita2020equivalence,kawabata2019classification}, including anomalous boundary modes~\cite{lee2016anomalous,kunst2018biorthogonal,yao2018edge,yao2018chern}, the non-Hermitian skin effect (NHSE)~\cite{okuma2020topological,borgnia2020nonhermitian,lee2019anatomy,zhang2022review, roy_se1, roy_se2, roy_se3}, unconventional criticality~\cite{ashida2017parity,nakagawa2018nonhermitian,yamamoto2019theory}, unidirectional invisibility~\cite{lin2011unidirectional,regensburger2012parity,feng2014singlemode}, mode switching~\cite{doppler2016dynamically,peng2014parity,xu2016topological}, and exceptional-point sensing~\cite{wiersig2014enhancing,chen2017exceptional,hodaei2017enhanced}.

In quantum platforms, however, realizing an effective non-Hermitian Hamiltonian requires postselecting null-measurement trajectories without quantum jumps, incurring an exponential sampling cost~\cite{xiao2020observation,xiao2021observation,song2019nonhermitian}. An  alternative route is to analyze unconditional dynamics via the single-particle damping matrix derived from the Lindblad superoperator~\cite{prosen2008third,song2019nonhermitian,he2022damping,yang2022liouvillian}. Within this framework, the spectral topology directly governs single-particle correlations and relaxation~\cite{haga2021liouvillian,lee2019topological,hegde2023edge,bpena2025entanglement}, nontrivial periodic-boundary (PBC) point-gap winding triggers the Liouvillian skin effect - the open-system counterpart of the NHSE - in which eigenstates are exponentially accumulated at one edge~\cite{yokomizo2019nonbloch,zhang2020correspondence,okuma2020topological} and enforces unidirectional chiral damping subject to an information constraint~\cite{song2019nonhermitian,liu2020helical,liu2021information,gou2020tunable}.

In addition to the dissipative nonreciprocity, deterministic quasiperiodicity provides a canonical route to spatial localization that has been extensively realized in ultracold atomic, photonic, and synthetic lattice experiments~\cite{anderson1958absence,abrahams1979scaling,roati2008anderson}. The one-dimensional Aubry-Andr\'{e}-Harper (AAH) model~\cite{harper1955single,aubry1980analyticity,hofstadter1976energy,jitomirskaya1999metal,ganeshan2013topological} exhibits a sharp self-dual localization transition between extended Bloch-like states and exponentially localized states, while generalized AAH lattices with off-diagonal or short-range hopping modulations support energy-dependent mobility edges~\cite{meier2018observation,xiao2021scibull}. Combining quasiperiodicity with non-Hermiticity uncovers rich competitions between bulk Anderson-like localization and boundary skin accumulation~\cite{hatano1996localization,hamazaki2019nonhermitian,jiang2019interplay,longhi2019topological,liu2020nonhermitian,zhang2020skin,tang2021localization,longhi2021phase,zeng2020winding,zeng2020topological,liu2021localization,zhang2020scichina,kawabata2021nonunitary}. In open generalized AAH chains, hopping modulation drives non-Bloch anti-parity-time symmetry breaking~\cite{longhi2019optlett,longhi2019probing}, closes periodic-boundary point gaps, suppresses chiral damping, and induces scale-free localization~\cite{he2022damping,li2020critical}, whereas driven-dissipative ladders tune skin localization lengths, trigger unipolar-to-bipolar skin crossovers, and lift directional information constraints~\cite{roy2026controlling,li2020topological,weidemann2020topological}. Including internal spin degrees of freedom via Rashba spin-orbit coupling further hybridizes spin channels, induces spin-momentum locking, and reshapes the non-Bloch generalized Brillouin zone trajectories~\cite{manchon2015new,bahari2016zeeman,lieu2018topological,yin2018geometrical,okuma2020topological,liu2020helical}. However, most prior studies rely on explicit onsite quasiperiodic potentials or directly engineered nonreciprocal coherent hoppings;  instead here we explore a distinct, purely dissipative mechanism in which simple local jump operators carry a general static reservoir gauge phase modulated directly by an AAH potential alongside intercell Rashba spin-orbit (RSO) coupling.  Introducing a quasiperiodic phase modulation establishes long-range phase correlations across the lattice while keeping the onsite potential uniform, allowing dissipative interference alone to compete with and suppress the skin effect~\cite{roy2025aperiodic,roy2021reentrant}. By coupling coherent intracell tunneling to these phase-twisted dissipative channels, this synthetic reservoir flux generates directional hopping asymmetry and induces a crossover from boundary skin modes to extended and scale-free localized states.

\begin{figure}[t]
    \centering
    \includegraphics[width=\columnwidth]{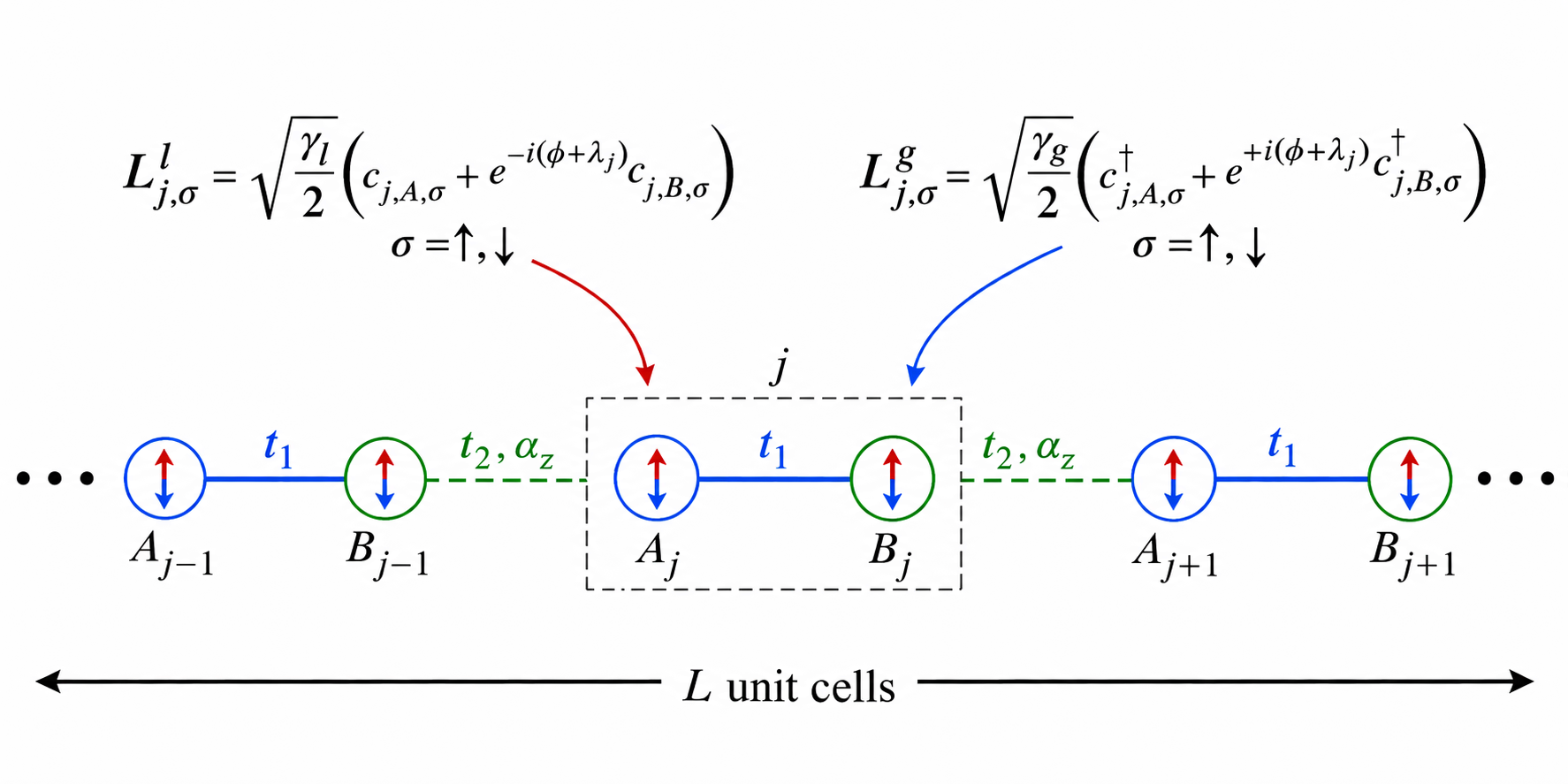}
    \caption{Schematic illustration of the one-dimensional bipartite lattice comprising $L$ unit cells, each containing two sublattice sites, $A$ and $B$. The solid and dashed lines represent the intracell hopping $t_1$ and intercell hopping $t_2$, respectively, with Rashba spin--orbit coupling $\alpha_z$ incorporated into the intercell coupling. The phase ($\phi$) of the jump operators is modulated by the Aubry--Andr\'e--Harper (AAH) potential $\lambda_j$ via $\phi \to \phi + \lambda_j$.}
    \label{fig:schematic}
\end{figure}

A key open question is therefore how the NHSE, bulk delocalization, and real-time damping dynamics are jointly governed by a general static reservoir gauge phase, its quasiperiodic modulation, and Rashba spin-orbit coupling. To address this, we investigate an open one-dimensional spin-orbit-coupled Su-Schrieffer-Heeger chain coupled to local single-particle loss and gain reservoirs (Fig.~\ref{fig:schematic}). Imprinting both a tunable static gauge phase and an AAH phase modulation onto the relative phase between sublattice jump operators maps the Lindblad damping matrix onto a generalized dimerized AAH model with spatially modulated nonreciprocal intracell hopping phases, while keeping the onsite potential completely uniform. By combining complex open- and periodic-boundary (OBC and PBC) eigenspectra, finite-size scaling of the spectrum-averaged mean inverse participation ratio and its participation dimension, and real-time single-particle covariance propagation, we uncover an NHSE-to-extended-to-mixed phase transition driven solely by the quasiperiodic dissipative phase modulation, where the eigenstates evolve from exponentially localized boundary skin modes supporting unidirectional chiral transport, across a Bessel-zero point-gap closure where the net spatial asymmetry vanishes into a delocalized extended phase characterized by symmetric wave-packet spreading, and finally into a mixed regime where localized and extended states coexist (scale-free localization) with attenuated propagation tails~\cite{he2022damping,roy2026controlling}. Furthermore, tuning the static gauge phase reverses the sign of the nonreciprocal hopping asymmetry and switches the boundary skin accumulation between the opposite edges, while at a $\pi/2$ static phase, the Rashba spin-orbit coupling preserves unmodulated OBC anti-parity-time symmetry and splits the single PBC point gap into disconnected subloops separated by a line gap without altering the underlying OBC localization sequence.

The remainder of this paper is organized as follows. Sec.~\ref{sec:model} derives the damping matrix and covariance dynamics; Sec.~\ref{sec:construction} introduces the phase-modulated intracell blocks and intercell Rashba couplings; Sec.~\ref{sec:matrices} constructs the OBC and PBC matrices; Sec.~\ref{sec:observables} defines the spectral, symmetry, and scaling observables; Sec.~\ref{sec:results} presents our numerical results; and Sec.~\ref{sec:conclusion} concludes.

% =====================================================================
\section{Model and Lindblad damping matrix}
\label{sec:model}
% =====================================================================

We consider a one-dimensional (1D) bipartite lattice consisting of
$L$ unit cells, where each unit cell $j\in\{1,2,\ldots,L\}$ contains
two sublattices ($\tau\in\{A,B\}$) and two internal spin states
($\sigma\in\{\uparrow,\downarrow\}$). Defining the four-component
fermionic annihilation spinor at unit cell $j$ as
$\mathbf{c}_j=(c_{j,A,\uparrow},c_{j,A,\downarrow},
c_{j,B,\uparrow},c_{j,B,\downarrow})^{T}$, the total single-particle
Hilbert space has dimension $4L$. In presence of a Markovian  reservoir, the density matrix $\rho$ evolves according to
the Lindblad master equation~\cite{breuer2002theory,lindblad1976generators},
\begin{equation}
    \frac{d\rho}{dt}
    =
    -i[H,\rho]
    +
    \sum_{\mu}
    \left(
    2L_{\mu}\rho L_{\mu}^{\dagger}
    -L_{\mu}^{\dagger}L_{\mu}\rho
    -\rho L_{\mu}^{\dagger}L_{\mu}
    \right),
    \label{eq:lindblad_master}
\end{equation}
where $H=\sum_{\alpha,\beta}h_{\alpha\beta}c_{\alpha}^{\dagger}c_{\beta}$
is the coherent tight-binding Hamiltonian, with composite indices
$\alpha,\beta\equiv\{j,\tau,\sigma\}$, and $L_\mu$ denotes the
Lindblad jump operators. Because a quadratic Hamiltonian combined with linear
single-particle loss ($L_{\mu}^{l}=\sum_{\alpha}D_{\mu\alpha}^{l}c_{\alpha}$)
and gain ($L_{\mu}^{g}=\sum_{\alpha}D_{\mu\alpha}^{g}c_{\alpha}^{\dagger}$)
jump operators preserve Gaussianity, the full many-body density-matrix
dynamics  via application of Wick's theorem reduces to a closed hierarchy of two-point
correlations. Consequently, the equation of motion for the single-particle
covariance matrix $\Delta_{\alpha\beta}=\mathrm{Tr}[c_{\alpha}^{\dagger}c_{\beta}\rho]$
is completely governed by the non-Hermitian damping matrix~\cite{song2019nonhermitian, he2022damping}
\begin{equation}
    X=ih^{T}-\left(M_l^{T}+M_g\right),
    \label{eq:damping_matrix_general}
\end{equation}
where the components of the $M$ matrices are given by
$(M_l)_{\alpha\beta}=\sum_{\mu}(D_{\mu\alpha}^{l})^{*}D_{\mu\beta}^{l}$
and
$(M_g)_{\alpha\beta}=\sum_{\mu}(D_{\mu\alpha}^{g})^{*}D_{\mu\beta}^{g}$.
This damping-matrix formulation provides a direct, postselection-free
route to the spectral properties of  open quantum system.  To diagnose the non-Hermitian skin effect (NHSE) and localization-delocalization transitions via real-time information propagation~\cite{liu2021information}, we track the evolution of the single-particle covariance matrix $\Delta(t)$ governed by
\begin{equation}
    \frac{d\Delta(t)}{dt} = X\Delta(t) + \Delta(t)X^{\dagger} + 2M_g,
    \label{eq:covariance_eom}
\end{equation}
whose formal solution under pure loss ($M_g=0$) is given by
\begin{equation}
\Delta(t) = e^{Xt}\Delta(0)e^{X^{\dagger}t}.
\label{eq:cov_sol}
\end{equation}
Initializing a localized single-particle excitation at a reference unit cell $x_0$ in an open chain, $\Delta(0)=\mathrm{diag}(\delta_{j,x_0}\mathbb{I}_4)/4$, the normalized local particle-density deviation at unit cell $x$ is defined as
\begin{equation}
    \frac{\tilde{n}_x(t)}{\tilde{n}_{x_0}(0)}
    =
    \frac{\sum_{\tau,\sigma}\Delta_{x,\tau,\sigma;\,x,\tau,\sigma}(t)}
         {\sum_{\tau,\sigma}\Delta_{x_0,\tau,\sigma;\,x_0,\tau,\sigma}(0)}.
    \label{eq:density_deviation}
\end{equation}
Where $\tau \in \{A, B\}$ and $\sigma \in \{\uparrow, \downarrow\}$ denote the sublattice and spin indices, respectively. Depending on the  structure of the jump operators, nonreciprocal couplings in $X$ can induce the NHSE, generating directional amplification toward one boundary and exponential attenuation toward the other, which yields an asymmetric spatial envelope in $\max_t \ln|\tilde{n}_x(t)/\tilde{n}_{x_0}(0)|$. Conversely, suppressing the NHSE restores symmetric spreading in the extended regime, while strong quasiperiodic modulation attenuates the propagation tails in the mixed regime.

\section{Phase-modulated hoppings and Rashba coupling}
\label{sec:construction}
% =====================================================================

The coherent part of the system is described by the dimerized
tight-binding Hamiltonian \cite{ganeshan2013topological}
\begin{equation}
    H =
    \sum_{j=1}^{L}
    \left[
    t_1\mathbf{c}_{j,A}^{\dagger}\mathbb{I}_2\mathbf{c}_{j,B}
    +
    \mathbf{c}_{j,B}^{\dagger}
    \mathbf{M}\mathbf{c}_{j+1,A}
    +\mathrm{H.c.}
    \right],
    \label{eq:coherent_H}
\end{equation}
where
$\mathbf{c}_{j,\tau}=(c_{j,\tau,\uparrow},c_{j,\tau,\downarrow})^T$,
$t_1$ is the intracell hopping amplitude, and $\mathbb{I}_2$ is the
$2\times2$ identity matrix in spin space. The intercell hopping
matrix $\mathbf{M}=t_2\mathbb{I}_2+\mathbf{s}$ contains the
spin-conserving hopping $t_2$ and the Rashba spin--orbit coupling
$\mathbf{s}=-\alpha_z(i\sigma_y)$, where $\alpha_z$ denotes the RSO
coupling strength and $\sigma_y$ is the corresponding Pauli matrix.
Explicitly,
\begin{equation}
    \mathbf{M} =
    \begin{pmatrix}
        t_2 & -\alpha_z\\
        \alpha_z & t_2
    \end{pmatrix}.
    \label{eq:M_block}
\end{equation}

In addition to the coherent dynamics, each unit cell is coupled to
local loss and gain reservoirs. The corresponding Lindblad jump
operators are chosen as
\begin{align}
    L_{j,\sigma}^{l}
    &=
    \sqrt{\frac{\gamma_l}{2}}
    \left(
    c_{j,A,\sigma}
    +e^{-i(\phi+\lambda_j)}c_{j,B,\sigma}
    \right),
    \label{eq:loss_op}\\
    L_{j,\sigma}^{g}
    &=
    \sqrt{\frac{\gamma_g}{2}}
    \left(
    c_{j,A,\sigma}^{\dagger}
    +e^{+i(\phi+\lambda_j)}c_{j,B,\sigma}^{\dagger}
    \right),
    \label{eq:gain_op}
\end{align}
where $\gamma_l$ and $\gamma_g$ are the loss and gain rates,
respectively, and $\phi$ is a static gauge phase. The
position-dependent phase
$\lambda_j=\lambda\cos(2\pi\alpha j+\delta)$ introduces an
Aubry--Andr\'e--Harper quasiperiodic modulation of amplitude
$\lambda$, with inverse golden-mean frequency
$\alpha=(\sqrt{5}-1)/2$ and phason offset $\delta$.

The phases entering Eqs.~\eqref{eq:loss_op} and~\eqref{eq:gain_op}
are opposite for loss and gain. As a result, the dissipative
contribution to the damping matrix generates directed intracell
amplitudes of the form
\begin{equation}
    \bar{t}_{j,\pm}
    =
    t_1-i\frac{\gamma}{2}\,e^{\pm i(\phi+\lambda_j)},
    \qquad
    \gamma=\gamma_l+\gamma_g,
    \label{eq:tbar}
\end{equation}
rather than an on-site quasiperiodic potential. The static phase
$\phi$ sets a global forward/backward bias, while $\lambda_j$
superimposes an incommensurate spatial modulation of that bias.
Combining the coherent Hamiltonian with these dissipative
contributions, the damping matrix can be written as
\begin{equation}
    X=iH_{\mathrm{eff}}-\frac{\gamma}{2}\mathbb{I}_{4L},
    \label{eq:X_effective}
\end{equation}
where $H_{\mathrm{eff}}$ denotes the effective non-Hermitian
operator obtained after separating the uniform dissipative shift
$-\gamma/2$.

% =====================================================================
\section{Open-boundary and supercell Bloch representations}
\label{sec:matrices}
% =====================================================================
Under open boundary conditions, we index the two sublattices
consecutively across the $L$ unit cells by
$m,n\in\{1,2,\ldots,2L\}$. The resulting $4L\times4L$ damping
matrix can be expressed in terms of $2\times2$ spin blocks as
\begin{equation}
    (X_{\mathrm{OBC}})_{mn}
    =
    i\left(
    \delta_{m,n-1}\mathbf{t}_m
    +
    \delta_{m-1,n}\widetilde{\mathbf{t}}_n
    \right)
    -
    \frac{\gamma}{2}\delta_{m,n}\mathbb{I}_{2}.
    \label{eq:X_OBC_compact}
\end{equation}
The alternating intracell and intercell blocks are
$\mathbf{t}_{2j-1}=\bar{t}_{j,+}\mathbb{I}_2$,
$\widetilde{\mathbf{t}}_{2j-1}=\bar{t}_{j,-}\mathbb{I}_2$,
$\mathbf{t}_{2j}=\mathbf{M}$, and
$\widetilde{\mathbf{t}}_{2j}=\mathbf{M}^{\dagger}$, with
$\bar{t}_{j,\pm}$ given by Eq.~\eqref{eq:tbar}. The intercell
coupling incorporates the spin-dependent RSO contribution through
$\mathbf{M}$.

To access the bulk point-gap topology, we impose periodic boundary conditions by approximating the irrational frequency $\alpha=(\sqrt{5}-1)/2$ with the Fibonacci rational $p/q = 34/55$ ($p,q$ coprime), which restores discrete translational invariance over a $q$-cell supercell. Fourier transforming to crystal momentum $k\in[0,2\pi)$ in the supercell sublattice-spin basis $\hat{\mathbf{c}}_k = (\hat{\mathbf{c}}_{1,A,k}, \hat{\mathbf{c}}_{1,B,k},\ldots, \hat{\mathbf{c}}_{q,A,k}, \hat{\mathbf{c}}_{q,B,k})^T$ yields the $4q\times4q$ Bloch damping matrix with $2\times2$ block elements ($m,n\in\{1,2,\ldots,2q\}$)
\begin{multline}
    X(k)_{mn}
    =
    i\left(
    \delta_{m,n-1}\mathbf{t}_m
    +
    \delta_{m-1,n}\widetilde{\mathbf{t}}_n
    \right.
    \\
    \left.
    +
    \delta_{m,1}\delta_{n,2q}\mathbf{M}e^{-ik}
    +
    \delta_{m,2q}\delta_{n,1}\mathbf{M}^{\dagger}e^{ik}
    \right)
    -
    \frac{\gamma}{2}\delta_{m,n}\mathbb{I}_{2},
    \label{eq:X_PBC_compact}
\end{multline}
where the phase factors $e^{\pm ik}$ twist the boundary hoppings across adjacent supercells.
\begin{figure}[t]
    \centering
    \includegraphics[width=\columnwidth]{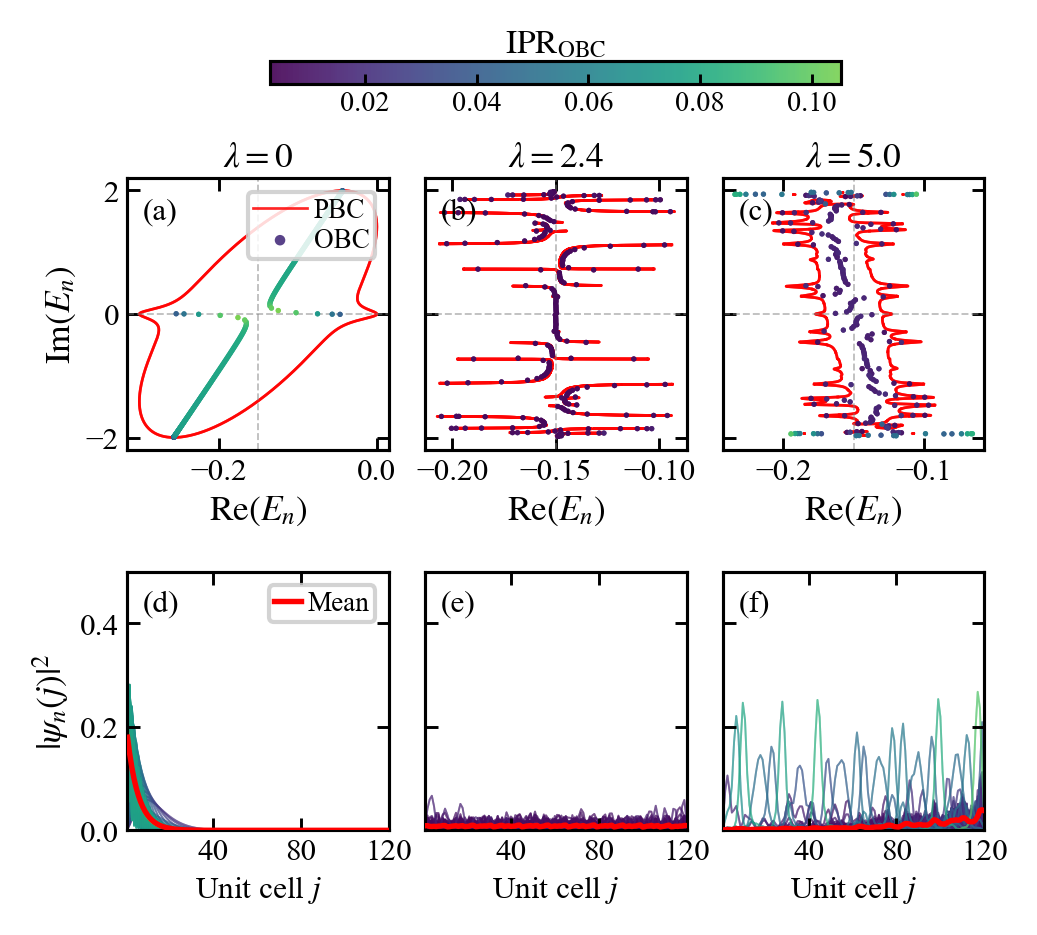}
    \caption{(a)--(c) Complex eigenspectra of the Liouvillian damping matrix $X$
    at $\phi=\pi/4$ under PBC (solid red curves) and OBC (solid circles,
    colored by $\mathrm{IPR}_{\mathrm{OBC}}$) for (a) $\lambda=0$,
    (b) $\lambda=2.4$, and (c) $\lambda=5.0$.
   (d)--(f) Corresponding spatial probability profiles $|\psi_n(j)|^2$ of all OBC right eigenstates (translucent curves, color-coded by $\mathrm{IPR}_{\mathrm{OBC}}$) along with their ensemble average (solid red curve). For $\lambda=0$, non-Hermitian skin modes accumulate at the
    left boundary; increasing the quasiperiodic modulation to $\lambda=2.4$
    delocalizes the eigenstates into an extended regime,
    while strong modulation ($\lambda=5.0$) yields a coexistence of localized and
    extended states. Other parameters are $t_1=t_2=1$, $\gamma=0.3$,
    $\alpha=(\sqrt{5}-1)/2$, $\delta=0$, $\alpha_z=0$, and $L=120$.}
    \label{fig:pi4_soc0}
\end{figure}
\begin{figure}[t]
    \centering
    \includegraphics[width=\columnwidth]{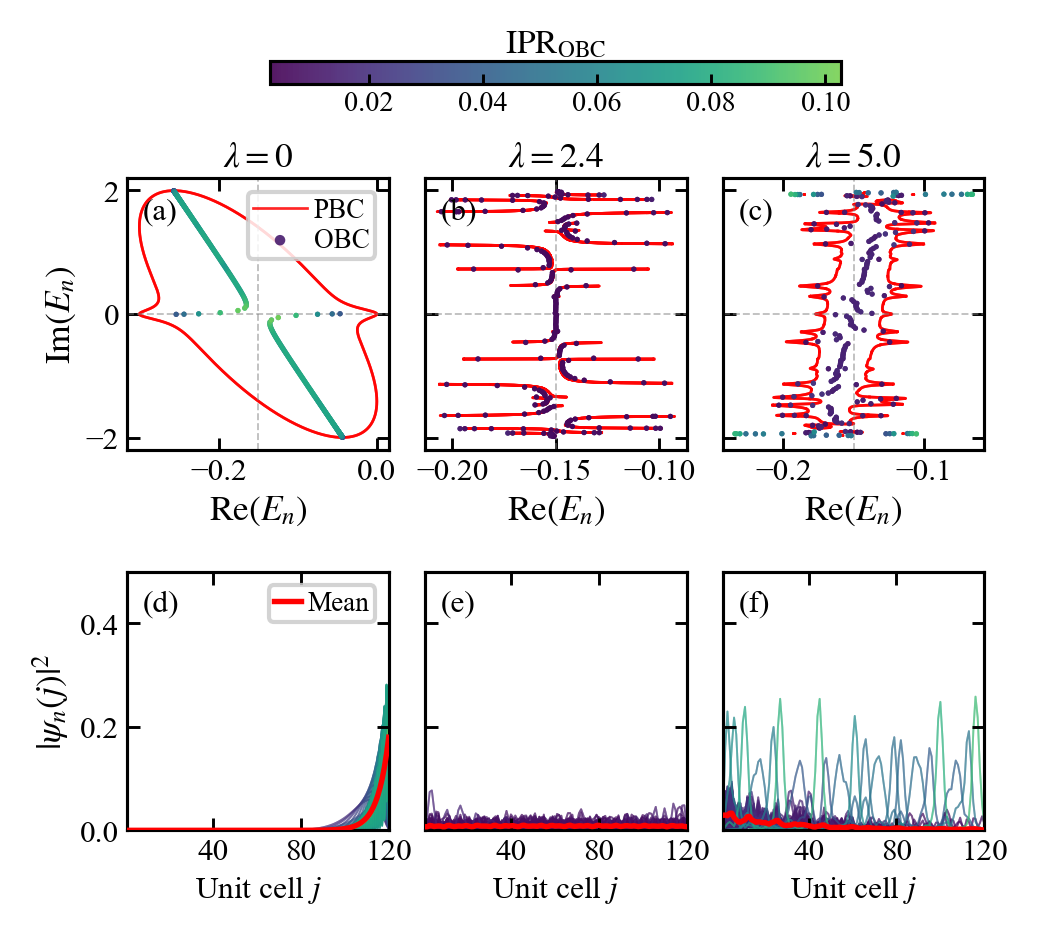}
    \caption{Complex eigenspectra (a)--(c) and OBC spatial profiles
    (d)--(f) at $\phi=5\pi/4$ for (a,d) $\lambda=0$,
    (b,e) $\lambda=2.4$, and (c,f) $\lambda=5.0$.
    Reflecting the sign reversal of the nonreciprocal hopping asymmetry,
    the eigenspectra form a mirror image of the $\phi=\pi/4$ case with
    non-Hermitian skin modes accumulating at the opposite (right) boundary
    ($j=L$) for $\lambda=0$, before delocalizing into an extended regime at
    $\lambda=2.4$ and a mixed regime  at
    $\lambda=5.0$. All other parameters and plotting conventions are the
    same as in Fig.~\ref{fig:pi4_soc0}.}
    \label{fig:5pi4_soc0}
\end{figure}
% =====================================================================
\section{Spectral and localization observables}
\label{sec:observables}
% =====================================================================

Diagonalizing $X_{\mathrm{OBC}}$ and $X(k)$ yields the complex open- and periodic-boundary eigenspectra $\{E_n^{\mathrm{OBC}}\}$ ($n=1,\ldots,4L$) and $\{E_m^{\mathrm{PBC}}(k)\}$ ($m=1,\ldots,4q$), respectively, with the normalized $n$-th right OBC eigenstate expanded in the site-sublattice-spin basis as $\ket{\psi_n}=\sum_{j=1}^{L}\sum_{\tau\in\{A,B\}}\sum_{\sigma\in\{\uparrow,\downarrow\}}\psi_{n;j,\tau,\sigma}\ket{j,\tau,\sigma}$.

To characterize spatial localization across the spectrum, we evaluate the inverse participation ratio ($\mathrm{IPR}_n$) and its spectrum-averaged mean ($\mathrm{MIPR}$),
\begin{align}
    \mathrm{IPR}_n
    &=
    \sum_{j=1}^{L}\sum_{\tau\in\{A,B\}}
    \sum_{\sigma\in\{\uparrow,\downarrow\}}
    |\psi_{n;j,\tau,\sigma}|^4,
    \label{eq:IPR} \\
    \mathrm{MIPR}(L)
    &=
    \frac{1}{4L}\sum_{n=1}^{4L}\mathrm{IPR}_n.
    \label{eq:MIPR}
\end{align}
The localized modes retain a finite $\mathrm{IPR}_n$ as $L$ grows, whereas extended states scale as $\mathrm{IPR}_n\sim 1/L$. From the power-law scaling $\mathrm{MIPR}(L)\propto L^{-D_2}$, we extract the participation dimension $D_2 = -\lim_{L\rightarrow\infty}\ln[\mathrm{MIPR}(L)]/\ln L$, which distinguishes localized ($D_2\to 0$), extended ($D_2\to 1$), and mixed or critical ($0<D_2<1$) regimes.

To isolate the underlying symmetry structure without altering the spectral topology, we examine the shifted damping matrix $\tilde{X}=X+\frac{\gamma}{2}\mathbb{I}_{4L}$, which obeys anti-$\mathcal{PT}$ symmetry when $(\mathcal{PT})\,\tilde{X}\,(\mathcal{PT})^{-1}=-\tilde{X}$. Here $\mathcal{T}$ denotes complex conjugation ($\mathcal{T}i\mathcal{T}^{-1}=-i$), and $\mathcal{P}$ implements spatial inversion about the chain center ($j\leftrightarrow L+1-j$, $A\leftrightarrow B$, leaving spin invariant). In the anti-$\mathcal{PT}$-unbroken phase, the OBC eigenvalues of $\tilde{X}$ are purely imaginary, pinning $\mathrm{Re}(E_n^{\mathrm{OBC}})=-\gamma/2$, whereas symmetry breaking splits the real parts away from $-\gamma/2$.
% =====================================================================
\section{Results}
\label{sec:results}
% =====================================================================

\subsection{Complex spectra and the non-Hermitian skin effect}

\begin{figure}[t]
    \centering
    \includegraphics[width=\columnwidth]{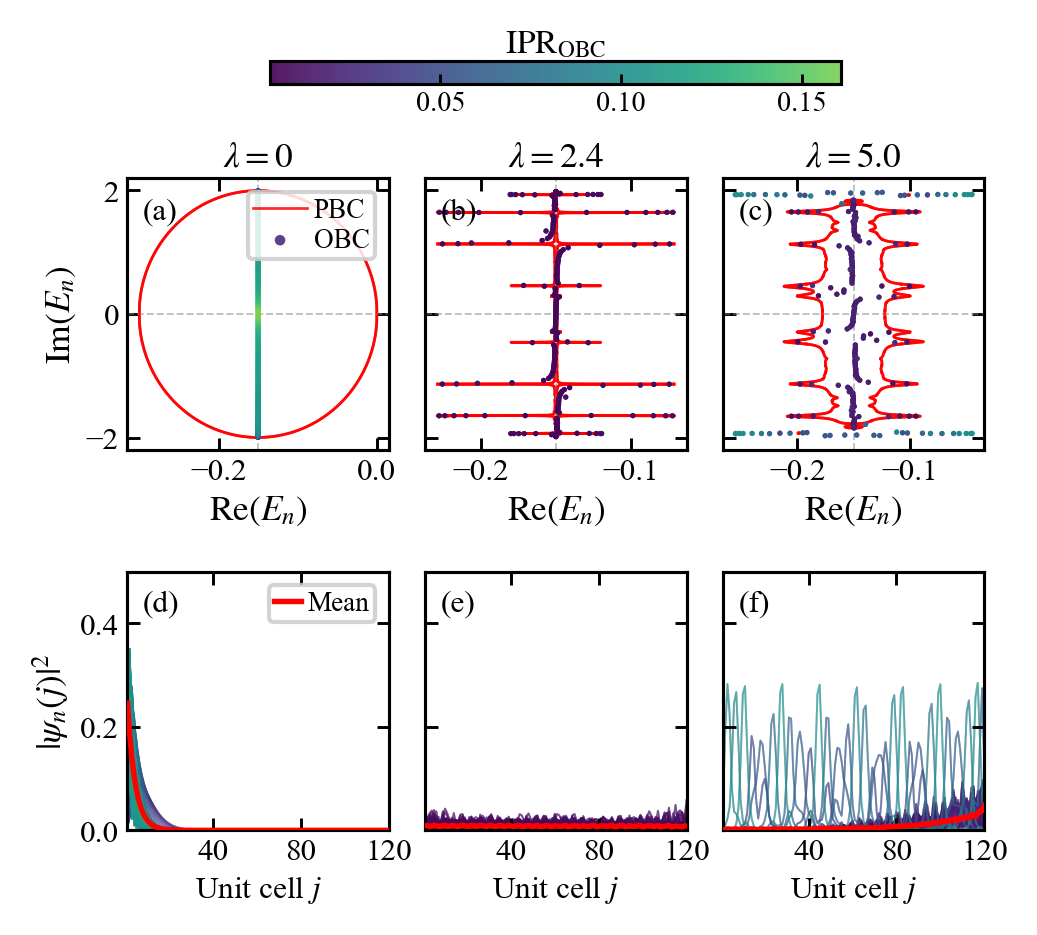}
    \caption{Same as Fig.~\ref{fig:pi4_soc0}, but at $\phi=\pi/2$.
    At $\lambda=0$, the OBC spectrum lies in an anti-$\mathcal{PT}$-unbroken
    phase enclosed by a pronounced PBC point gap, yielding NHSE-localized
    eigenstates. Increasing $\lambda$ triggers anti-$\mathcal{PT}$ symmetry
    breaking, the point gap closes near $\lambda\approx 2.4$ into an extended
    regime, and a mixed regime of localized and extended states emerges at
    larger $\lambda$.}
    \label{fig:pi2_soc_0}
\end{figure}

\begin{figure}[t]
    \centering
    \includegraphics[width=\columnwidth]{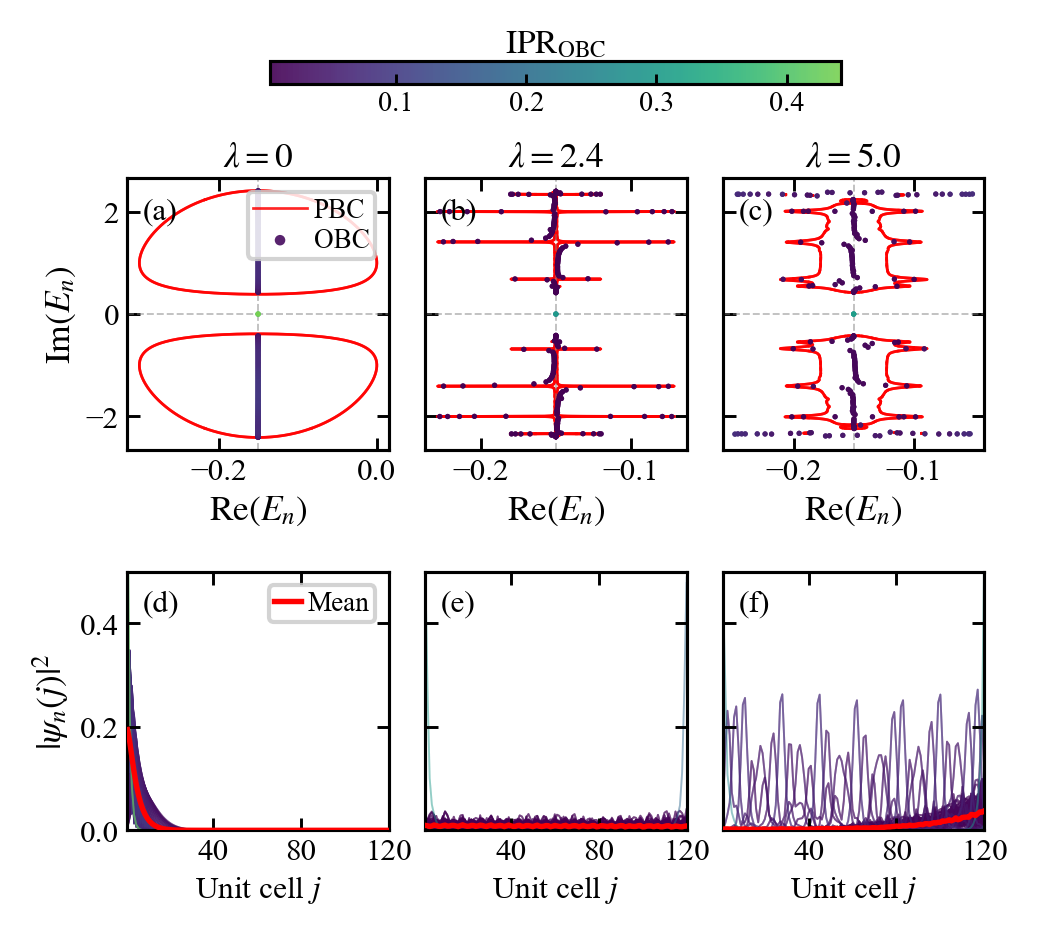}
    \caption{Same as Fig.~\ref{fig:pi2_soc_0}, with Rashba
    spin--orbit coupling $\alpha_z=1.0$. At $\lambda=0$, the single
    closed PBC point gap is split into subloops while anti-$\mathcal{PT}$
    symmetry remains unbroken under OBC, yielding NHSE eigenstates
    with suppressed boundary accumulation relative to $\alpha_z=0$.
    Near $\lambda\approx 2.4$, the PBC spectral loops collapse and the
    eigenstates delocalize into an extended regime, followed by a mixed
    regime of localized and extended states at larger $\lambda$.}
    \label{fig:120_pi2_soc_alphaz_1.0}
\end{figure}

Having established the open- and periodic-boundary damping matrices alongside the localization and symmetry observables, we now examine how the interplay of the static gauge phase $\phi$, quasiperiodic modulation $\lambda$, and Rashba spin-orbit coupling $\alpha_z$ governs the emergence and suppression of the NHSE. Figures~\ref{fig:pi4_soc0}--\ref{fig:120_pi2_soc_alphaz_1.0} contrast the complex OBC and PBC eigenspectra with the spatial profiles of the corresponding OBC right eigenstates across representative parameter regimes. Throughout these panels, solid dots denote OBC eigenvalues colored by the $\mathrm{IPR}_{\mathrm{OBC}}$ of each right eigenstate, while solid red curves trace the PBC spectrum.

To see clearly how the static reservoir phase $\phi$, the quasiperiodic modulation $\lambda$, and Rashba spin-orbit coupling $\alpha_z$ reshape the system, we examine the two representative phases $\phi=\pi/4$ and $\phi=\pi/2$ separately. Studying both phases side by side reveals two major physical distinctions. First, in the unmodulated limit ($\lambda=0$), $\phi=\pi/2$ preserves anti-$\mathcal{PT}$ symmetry, all open-boundary eigenvalues collapse onto a single vertical line at $\mathrm{Re}(E_n^{\mathrm{OBC}})=-\gamma/2$, meaning every eigenmode shares the exact same (uniform) decay rate. By contrast, at $\phi=\pi/4$, anti-$\mathcal{PT}$ symmetry is already broken even at $\lambda=0$, spreading the eigenvalues horizontally away from $-\gamma/2$ so that different eigenstates experience distinct decay rates. Second, $\phi=\pi/2$ hosts protected topological zero-energy edge modes pinned at the center of the spectrum ($\mathrm{Im}(E_n^{\mathrm{OBC}})=0$), whereas these zero-energy topological modes are absent at $\phi=\pi/4$.

We begin with $\phi=\pi/4$ in the spin-decoupled limit ($\alpha_z=0$), shown in Fig.~\ref{fig:pi4_soc0}. Because anti-$\mathcal{PT}$ symmetry remains broken for all modulation strengths, the OBC eigenvalues (solid dots) spread across a broad range of real parts around $\mathrm{Re}(E_n^{\mathrm{OBC}})=-\gamma/2$ in all three spectral panels [Figs.~\ref{fig:pi4_soc0}(a)--\ref{fig:pi4_soc0}(c)]. At $\lambda=0$, the PBC spectrum (red loop) encloses a wide point gap around the OBC eigenvalues [Fig.~\ref{fig:pi4_soc0}(a)], which directly drives a strong NHSE, as seen in the corresponding spatial profile [Fig.~\ref{fig:pi4_soc0}(d)], almost all the OBC eigenstates pile up exponentially at the left boundary ($j=1$) with high $\mathrm{IPR}_{\mathrm{OBC}}$ values. Increasing the quasiperiodic phase modulation to $\lambda=2.4$ drastically shrinks the horizontal width of the spectrum and collapses the PBC point gap so that the OBC and PBC spectra become virtually identical [Fig.~\ref{fig:pi4_soc0}(b)]. This spectral coincidence between OBC and PBC implies the absence of the NHSE, and the eigenstates spread uniformly across the entire bulk in an extended phase [Fig.~\ref{fig:pi4_soc0}(e)]. Pushing the modulation further to $\lambda=5.0$ broadens the real-part spread of the eigenvalues [Fig.~\ref{fig:pi4_soc0}(c)] and drives the system into a mixed regime [Fig.~\ref{fig:pi4_soc0}(f)], where spatially localized bulk states coexist alongside extended states.

Shifting the static gauge phase by $\pi$ to $\phi=5\pi/4$ ($\alpha_z=0$) reverses the sign of the nonreciprocal hopping asymmetry while keeping the same broken anti-$\mathcal{PT}$ symmetry, as shown in Fig.~\ref{fig:5pi4_soc0}. Consequently, the complex OBC and PBC spectra in Figs.~\ref{fig:5pi4_soc0}(a)--\ref{fig:5pi4_soc0}(c) appear as mirror reflections across $\mathrm{Re}(E)=-\gamma/2$ of the $\phi=\pi/4$ case. Comparing the spatial profiles directly confirms this directional reversal, at $\lambda=0$, the skin modes switch sides and accumulate exponentially at the opposite, that is the right boundary ($j=L$) [Fig.~\ref{fig:5pi4_soc0}(d)]. At $\lambda=2.4$, the PBC point gap collapses onto the OBC spectrum so that both coincide - signaling no skin effect - and the states delocalize into extended bulk modes [Fig.~\ref{fig:5pi4_soc0}(e)], before entering a mixed phase of coexisting localized and extended states at $\lambda=5.0$ [Fig.~\ref{fig:5pi4_soc0}(f)].

A different value of $\phi$, namely $\phi=\pi/2$ ($\alpha_z=0$) in Fig.~\ref{fig:pi2_soc_0} highlights the distinctive physics of the anti-$\mathcal{PT}$-symmetric point. At $\lambda=0$, all the OBC eigenvalues align strictly along the vertical line $\mathrm{Re}(E_n^{\mathrm{OBC}})=-\gamma/2$ inside a large, symmetric PBC point gap [Fig.~\ref{fig:pi2_soc_0}(a)], confirming that every mode decays at a uniform rate $\gamma/2$. Unlike the $\phi=\pi/4$ case, this spectrum also exhibits isolated topological zero-energy edge modes at $\mathrm{Im}(E_n^{\mathrm{OBC}})=0$ sitting inside the central gap between the upper and lower bulk bands, while the bulk states pile up strongly against the left edge via the NHSE [Fig.~\ref{fig:pi2_soc_0}(d)]. Introducing finite quasiperiodic modulation $\lambda$ immediately breaks the anti-$\mathcal{PT}$ symmetry and the scenario shifts from  the uniform-decay condition. Near $\lambda=2.4$, the PBC point gap collapses completely so that the OBC and PBC spectra coincide [Fig.~\ref{fig:pi2_soc_0}(b)], confirming the absence of the NHSE and yielding fully extended eigenstates across the lattice [Fig.~\ref{fig:pi2_soc_0}(e)]. Increasing the modulation further to $\lambda=5.0$ broadens the real-part spread of the eigenvalues [Fig.~\ref{fig:pi2_soc_0}(c)] and produces a mixed regime in which localized states and extended states coexist [Fig.~\ref{fig:pi2_soc_0}(f)].

Finally, Fig.~\ref{fig:120_pi2_soc_alphaz_1.0} shows how turning on finite Rashba spin-orbit coupling ($\alpha_z=1.0$) modifies the $\phi=\pi/2$ physics by hybridizing the spin-up and spin-down channels. Remarkably, at $\lambda=0$, Rashba coupling preserves the unmodulated anti-$\mathcal{PT}$ symmetry, all the OBC eigenvalues remain pinned on the single vertical line $\mathrm{Re}(E_n^{\mathrm{OBC}})=-\gamma/2$ with a uniform decay rates, and the topological zero-energy modes remain intact [Fig.~\ref{fig:120_pi2_soc_alphaz_1.0}(a)]. At the same time, spin-orbit hybridization splits the single PBC point gap into two subloops separated by a central line gap and softens the left-edge skin accumulation [Fig.~\ref{fig:120_pi2_soc_alphaz_1.0}(d)] compared to the $\alpha_z=0$ case. Once $\lambda\neq 0$ breaks the  anti-$\mathcal{PT}$ symmetry, the spectrum spreads horizontally again, at $\lambda=2.4$, the PBC loops collapse so that the OBC and PBC spectra match closely [Fig.~\ref{fig:120_pi2_soc_alphaz_1.0}(b)], again signaling the suppression of the skin effect as the eigenstates delocalize across the bulk [Fig.~\ref{fig:120_pi2_soc_alphaz_1.0}(e)], whereas at $\lambda=5.0$, the real-part spread of the eigenvalues broadens again [Fig.~\ref{fig:120_pi2_soc_alphaz_1.0}(c)] and the system enters the mixed regime of coexisting localized and extended states [Fig.~\ref{fig:120_pi2_soc_alphaz_1.0}(f)]. Thus, while Rashba spin-orbit coupling reshapes the bulk PBC loop topology and tempers boundary localization, it preserves the overall NHSE-to-extended-to-mixed localization sequence across $\lambda$.

To understand why the PBC point gap collapses onto the OBC spectrum - eliminating the NHSE - near $\lambda \approx 2.4$ regardless of the static gauge phase $\phi$, we examine the local directional hopping asymmetry across each dimer. From Eq.~\eqref{eq:tbar}, the squared magnitudes of the forward and backward intracell hoppings at unit cell $j$ are given by
\begin{equation}
    |\bar{t}_{j,\pm}|^2 = t_1^2 + \frac{\gamma^2}{4} \pm t_1\gamma\left(\sin\phi\cos\lambda_j + \cos\phi\sin\lambda_j\right),
    \label{eq:hopping_asymmetry}
\end{equation}
so that the local forward--backward imbalance $|\bar{t}_{j,+}|^2 - |\bar{t}_{j,-}|^2 = 2t_1\gamma(\sin\phi\cos\lambda_j + \cos\phi\sin\lambda_j)$ oscillates from cell to cell with $\lambda_j = \lambda\cos(2\pi\alpha j + \delta)$. Expanding the oscillatory factors via the Jacobi--Anger identities,
\begin{equation}
\begin{aligned}
    \cos\lambda_j &= J_0(\lambda) + 2\sum_{m=1}^{\infty} (-1)^m J_{2m}(\lambda)\cos\left[2m(2\pi\alpha j + \delta)\right], \\
    \sin\lambda_j &= 2\sum_{m=0}^{\infty} (-1)^m J_{2m+1}(\lambda)\cos\left[(2m+1)(2\pi\alpha j + \delta)\right],
\end{aligned}
    \label{eq:jacobi_anger}
\end{equation}
reveals how the quasiperiodic phase modulation averages over the lattice. Because $\alpha = (\sqrt{5}-1)/2$ is irrational, all oscillating harmonics ($m \ge 1$ for cosine and $m \ge 0$ for sine) have zero spatial mean across the chain, meaning the entire $\cos\phi\sin\lambda_j$ contribution averages out identically to zero. Consequently, the net macroscopic directional bias across the system is governed solely by the static zeroth-order Bessel component,
\begin{equation}
    \overline{|\bar{t}_{j,+}|^2 - |\bar{t}_{j,-}|^2} = 2t_1\gamma J_0(\lambda)\sin\phi.
    \label{eq:net_bias}
\end{equation}
At the first root of the zeroth-order Bessel function, $J_0(\lambda) = 0$ ($\lambda \approx 2.405 \approx 2.4$), this net directional bias vanishes identically for every choice of $\phi$. Deprived of global nonreciprocity, the PBC point gap collapses so that the OBC and PBC spectra coincide - confirming the absence of the skin effect - and the eigenstates delocalize into extended bulk states across all gauge phases, in quantitative agreement with Figs.~\ref{fig:pi4_soc0}--\ref{fig:120_pi2_soc_alphaz_1.0}.
\begin{figure}[t]
    \centering
    \includegraphics[width=\columnwidth]{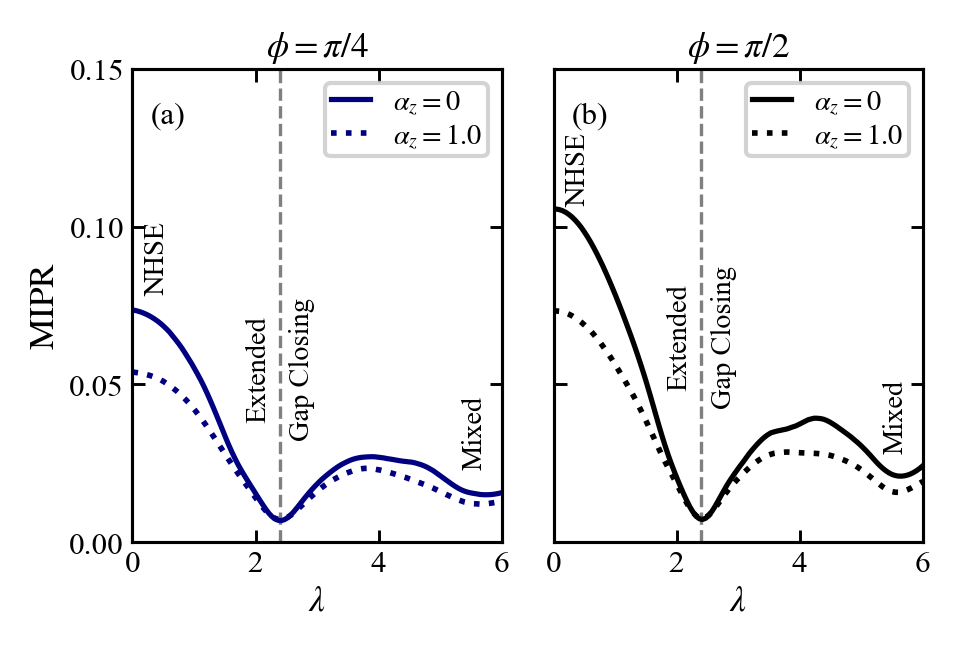}
    \caption{Spectrum-averaged $\mathrm{MIPR}$ as a function of the
    AAH modulation strength $\lambda$ for (a) $\phi=\pi/4$ and
    (b) $\phi=\pi/2$, comparing $\alpha_z=0$ (solid lines) and
    $\alpha_z=1.0$ (dashed lines). Both panels exhibit strong
    boundary localization ($\mathrm{NHSE}$) at $\lambda=0$, a
    pronounced dip near $\lambda\approx 2.4$ marking delocalization
    into extended states, and an intermediate plateau at larger
    $\lambda$ indicative of a mixed regime. All other parameters are
    the same as in Fig.~\ref{fig:pi4_soc0}.}
    \label{fig:60_MIPR}
\end{figure}

While the spectra and spatial profiles at discrete modulation strengths capture the qualitative regimes, tracking the spectrum-averaged $\mathrm{MIPR}$ [Eq.~\eqref{eq:MIPR}] continuously across $\lambda$ provides a quantitative map of the entire localization crossover, as shown in Fig.~\ref{fig:60_MIPR}. For both choices for the static gauge phases $\phi=\pi/4$ [Fig.~\ref{fig:60_MIPR}(a)] and $\phi=\pi/2$ [Fig.~\ref{fig:60_MIPR}(b)], and in both the spin-decoupled ($\alpha_z=0$) and spin-orbit-coupled ($\alpha_z=1.0$) limits, the $\mathrm{MIPR}$ traces characteristic non-monotonic trajectories across three distinct regions. At $\lambda=0$, the $\mathrm{MIPR}$ starts at a pronounced maximum, reflecting the strong boundary accumulation of nearly all eigenstates under the NHSE. As $\lambda$ increases from zero, the quasiperiodic phase modulation progressively weakens the net directional hopping bias $J_0(\lambda)\sin\phi$, driving a steady decline in $\mathrm{MIPR}$ until it reaches a sharp global minimum right around the Bessel-zero point $\lambda \approx 2.4$. At this dip, the eigenstates spread across the entire lattice in the delocalized extended regime, where the $\mathrm{MIPR}$ approaches its minimal $\mathcal{O}(1/L)$ scaling floor. Increasing $\lambda$ beyond $\lambda \approx 2.4$ reverses this trend, instead of returning to boundary skin accumulation, strong quasiperiodic modulation begins to localize a portion of the bulk states, causing the $\mathrm{MIPR}$ to rise again and settle onto an intermediate plateau for around $\lambda = 5.0$ that marks the mixed regime of coexisting localized and extended eigenstates . Comparing the two coupling curves further shows that finite Rashba spin-orbit coupling ($\alpha_z=1.0$) noticeably lowers the initial $\mathrm{MIPR}$ peak at small $\lambda$ by hybridizing spin channels and softening the boundary skin accumulation, while preserving the exact location of the $\lambda \approx 2.4$ minimum and the subsequent mixed-regime plateau at $\lambda = 5.0$.
\begin{figure}[t]
    \centering
    \includegraphics[width=\columnwidth]{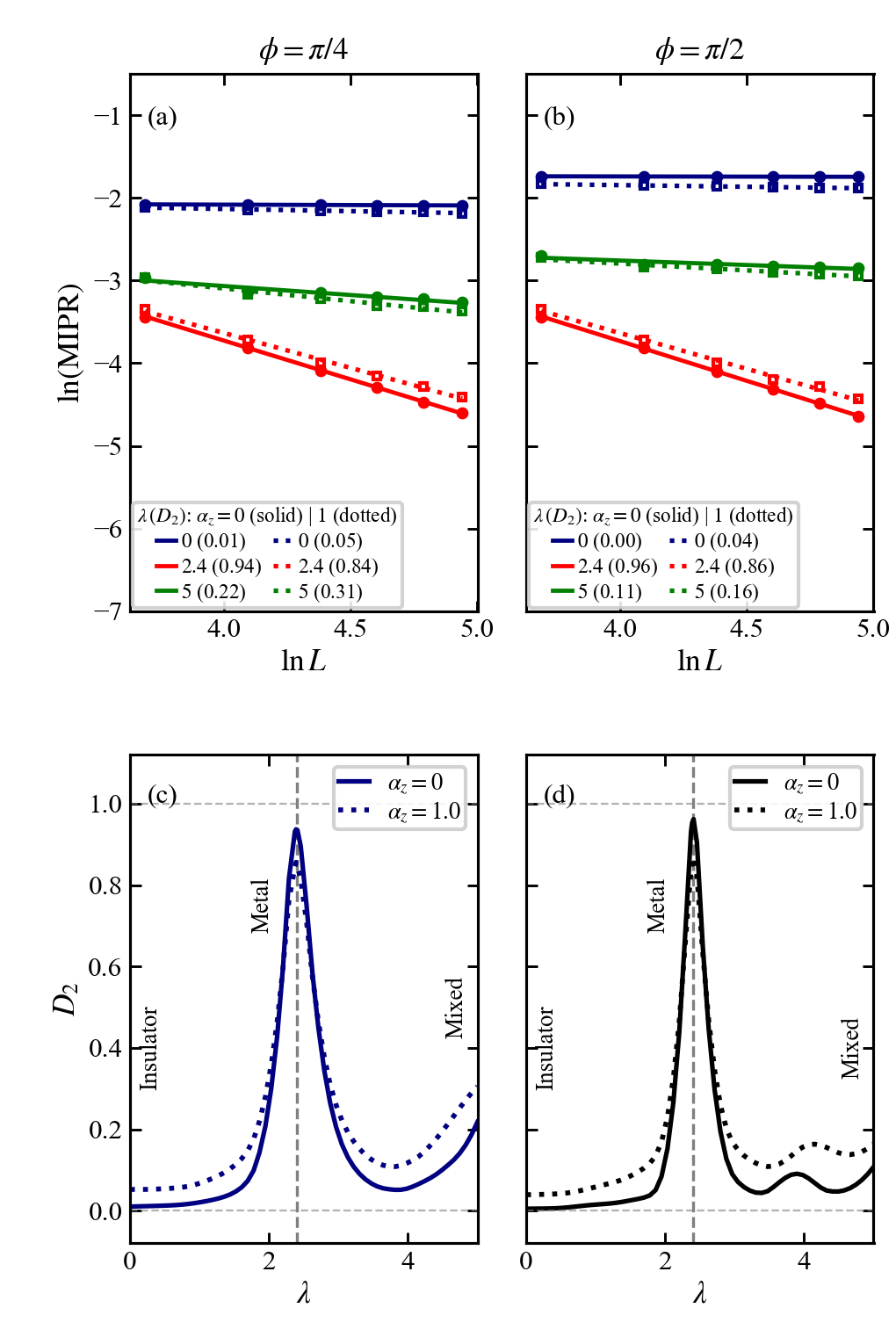}
    \caption{(a),(b) Finite-size scaling of $\ln(\mathrm{MIPR})$ versus
    $\ln L$ ($L \in [40,140]$) for $\lambda = 0, 2.4,$ and $5.0$ at
    (a) $\phi=\pi/4$ and (b) $\phi=\pi/2$, without ($\alpha_z=0$,
    solid lines) and with ($\alpha_z=1.0$, dotted lines) Rashba SOC;
    linear fit slopes yield the fractal dimension $D_2$ listed in the
    legends. (c),(d) Corresponding participation dimension $D_2$
    versus $\lambda$, showing the transition across the insulating
    NHSE regime ($D_2\to 0$ at small $\lambda$), the delocalized
    metallic regime ($D_2\to 1$ near $\lambda\approx 2.4$), and the
    mixed regime with intermediate $D_2$ at larger $\lambda$. Other
    parameters match Fig.~\ref{fig:pi4_soc0}.}
    \label{fig:FSS_lnMIPR_D2}
\end{figure}
\subsection{Scale-free localization and the insulator--metal transition}

Because a single system size cannot distinguish true thermodynamic localization from finite-size skin accumulation or scale-free behavior, we examine the system-size scaling of $\mathrm{MIPR}(L)$ and extract the participation dimension $D_2$ from linear fits to $\ln[\mathrm{MIPR}(L)] = -D_2\ln L + \mathrm{const}$ in Fig.~\ref{fig:FSS_lnMIPR_D2}~\cite{roy2026controlling}. In standard tight-binding systems, bulk extended states spread uniformly across all sites so that $\mathrm{IPR}_n \sim 1/L$ ($D_2 \to 1$), whereas localized states remain confined to a finite number of sites with a size-independent $\mathrm{IPR}_n$ ($D_2 \to 0$). Conventional NHSE skin modes likewise produce $D_2 \to 0$ because their exponential boundary envelope is governed by a complex generalized quasimomentum whose localization length is independent of the chain length $L$. By contrast, when strong quasiperiodic modulation suppresses macroscopic skin accumulation and breaks the anti-$\mathcal{PT}$ symmetry, the eigenstates can enter into a mixed regime exhibiting scale-free localization - where the effective localization length grows with system size and the participation dimension acquires an intermediate value $0 < D_2 < 1$.

Tracking both the log-log scaling curves that is, $\ln[\mathrm{MIPR}(L)]$ versus $\ln L$ and the extracted participation dimension $D_2(\lambda)$ in Fig.~\ref{fig:FSS_lnMIPR_D2} confirm an insulator--metal--mixed sequence across both $\phi=\pi/4$ [Figs.~\ref{fig:FSS_lnMIPR_D2}(a) and~\ref{fig:FSS_lnMIPR_D2}(c)] and $\phi=\pi/2$ [Figs.~\ref{fig:FSS_lnMIPR_D2}(b) and~\ref{fig:FSS_lnMIPR_D2}(d)], regardless of whether RSO coupling is absent ($\alpha_z=0$) or present ($\alpha_z=1.0$). At $\lambda=0$, the $\ln[\mathrm{MIPR}(L)]$ curves remain nearly flat with increasing $\ln L$, and $D_2$ stays pinned near zero, confirming that the boundary skin modes retain a fixed, $L$-independent localization length. As $\lambda$ increases toward the Bessel-zero point $\lambda \approx 2.4$, the NHSE vanishes and the slope steepens sharply, $\ln[\mathrm{MIPR}(L)]$ decreases linearly with $\ln L$ at a rate approaching $-1$, driving $D_2 \to 1$ and signaling a delocalized metallic regime. Increasing the modulation further to $\lambda=5.0$ flattens the log-log slope once again, causing $D_2$ to settle onto an intermediate plateau ($0 < D_2 < 1$) that demonstrates scale-free spatial localization within a mixed phase of coexisting localized and extended eigenstates.
\begin{figure}[t]
    \centering
    \includegraphics[width=\columnwidth]{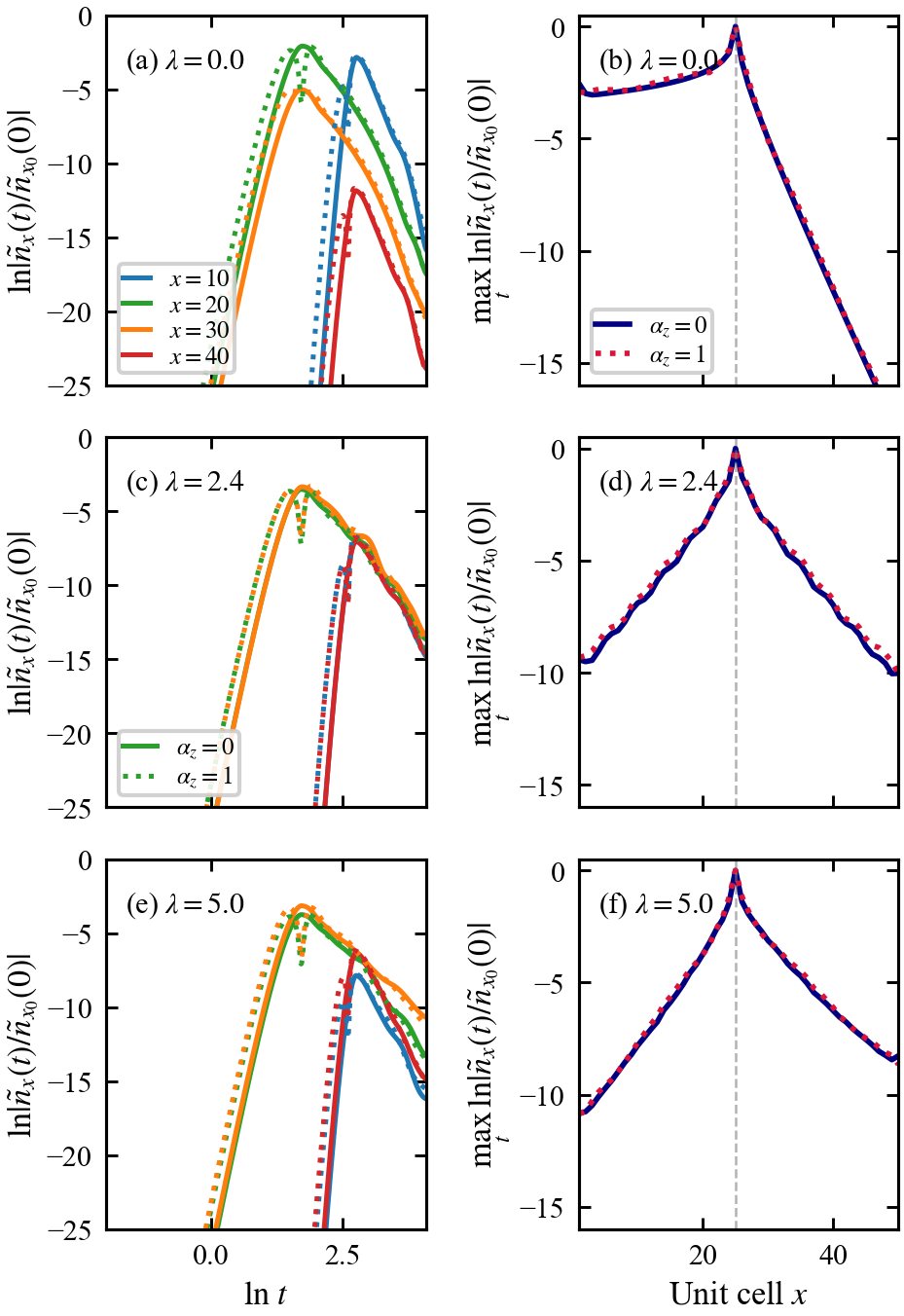}
    \caption{(a),(c),(e) Time evolution of the normalized local density deviation
    $\ln|\tilde{n}_x(t)/\tilde{n}_{x_0}(0)|$ at $x=10, 20, 30, 40$ following a
    localized excitation at $x_0=25$ ($\phi=\pi/2$, $L=50$) for (a),(b) $\lambda=0.0$,
    (c),(d) $\lambda=2.4$, and (e),(f) $\lambda=5.0$, comparing $\alpha_z=0$ (solid)
    and $\alpha_z=1$ (dotted). (b),(d),(f) Corresponding spatial profiles of the
    temporal maximum $\max_t \ln|\tilde{n}_x(t)/\tilde{n}_{x_0}(0)|$, illustrating
    the transition from chiral left-directed NHSE propagation at $\lambda=0.0$
    to symmetric spreading at $\lambda=2.4$ and attenuated spreading at
    $\lambda=5.0$. Other parameters match Fig.~\ref{fig:pi2_soc_0}.}
    \label{fig:LiuChen_InfoConstraint_pi2}
\end{figure}
\subsection{Real-time damping dynamics and tunable information constraint}

While the complex eigenspectra and finite-size $\mathrm{MIPR}$ scaling establish the static localization properties of the damping matrix, a key question for open quantum systems is how these regimes shape real-time particle and information transport. In open quadratic Lindbladian systems, nonreciprocal couplings produce an intrinsic dynamical asymmetry known as the information constraint~\cite{liu2021information}, whereby a localized excitation injected into the bulk propagates with unequal decay rates in opposite spatial directions, restricting signal flow to a preferred direction even before reaching the physical edges. Because our model crosses continuously from a boundary-accumulated NHSE phase ($\lambda=0$), through a delocalized extended phase ($\lambda\approx 2.4$), to a quasiperiodically localized mixed phase ($\lambda=5.0$), tracking its real-time covariance evolution directly reveals how quasiperiodic reservoir modulation tunes and reshapes this directional information constraint.

To observe this dynamical crossover directly, we inject a normalized single-particle excitation at the center $x_0 = 25$ of an open chain of length $L = 50$ at $\phi = \pi/2$ and monitor the subsequent evolution in Fig.~\ref{fig:LiuChen_InfoConstraint_pi2}~\cite{liu2021information}. The left column [Figs.~\ref{fig:LiuChen_InfoConstraint_pi2}(a), \ref{fig:LiuChen_InfoConstraint_pi2}(c), and \ref{fig:LiuChen_InfoConstraint_pi2}(e)] shows the time evolution of the normalized local density deviation $\ln|\tilde{n}_x(t)/\tilde{n}_{x_0}(0)|$ [Eq.~\eqref{eq:density_deviation}] at four representative positions on either side of the center ($x = 10, 20, 30, 40$). At each site $x$, the signal initially grows as the wave front arrives, reaches a temporal peak $\max_t \ln|\tilde{n}_x(t)/\tilde{n}_{x_0}(0)|$ that measures the transmitted signal strength, and then decays exponentially at long times due to uniform background loss. The right column [Figs.~\ref{fig:LiuChen_InfoConstraint_pi2}(b), \ref{fig:LiuChen_InfoConstraint_pi2}(d), and \ref{fig:LiuChen_InfoConstraint_pi2}(f)] plots the spatial profile of this temporal maximum across all unit cells, directly comparing the spin-decoupled limit ($\alpha_z = 0$, solid curves) with finite Rashba spin--orbit coupling ($\alpha_z = 1.0$, dotted curves).

In the unmodulated limit ($\lambda = 0.0$) [Figs.~\ref{fig:LiuChen_InfoConstraint_pi2}(a) and~\ref{fig:LiuChen_InfoConstraint_pi2}(b)], the NHSE enforces a strong directional information constraint toward the left boundary. Because $|\bar{t}_{j,-}| > |\bar{t}_{j,+}|$ at $\phi = \pi/2$, leftward hopping ($x \to x-1$) is favored over rightward hopping ($x \to x+1$). In the time traces of Fig.~\ref{fig:LiuChen_InfoConstraint_pi2}(a), sites to the left of the injection point ($x = 20$ and $x = 10$) reach much higher peak amplitudes than equidistant sites to the right ($x = 30$ and $x = 40$). Correspondingly, the spatial peak profile in Fig.~\ref{fig:LiuChen_InfoConstraint_pi2}(b) forms a starkly asymmetric envelope in which signal strength propagating toward the left boundary ($x < x_0$) is sustained by nonreciprocal amplification and decays slowly, whereas propagation toward the right boundary ($x > x_0$) drops exponentially with distance $|x - x_0|$. In the language of Ref.~\cite{liu2021information}, the opposite-direction propagator ratio $I_C(j_1, j_2, t) = I_+(j_1, j_2, t)/I_-(j_1, j_2, t)$ deviates strongly from unity, producing chiral damping for both $\alpha_z = 0$ and $\alpha_z = 1.0$.

Tuning the quasiperiodic phase modulation to the Bessel-zero point $\lambda = 2.4$ [Figs.~\ref{fig:LiuChen_InfoConstraint_pi2}(c) and~\ref{fig:LiuChen_InfoConstraint_pi2}(d)] lifts this directional information constraint. As shown by Eq.~\eqref{eq:net_bias}, the net hopping asymmetry $J_0(\lambda)\sin\phi$ vanishes at $\lambda \approx 2.405$, restoring directional balance ($I_C \to 1$) alongside the collapse of the PBC point gap onto the OBC spectrum. In Fig.~\ref{fig:LiuChen_InfoConstraint_pi2}(c), equidistant left and right sites ($x = 20$ with $x = 30$, and $x = 10$ with $x = 40$) now reach nearly identical peak amplitudes. As a result, the spatial peak envelope in Fig.~\ref{fig:LiuChen_InfoConstraint_pi2}(d) becomes symmetric around $x_0 = 25$ for both $\alpha_z = 0$ and $\alpha_z = 1.0$. Because the eigenstates are extended across the bulk ($D_2 \to 1$) in this metallic regime, the signal reaches both ends of the lattice with minimal spatial attenuation, showing that local reservoir modulation can switch the chain from unidirectional chiral damping to symmetric bidirectional transmission.

Increasing the modulation further to $\lambda = 5.0$ [Figs.~\ref{fig:LiuChen_InfoConstraint_pi2}(e) and~\ref{fig:LiuChen_InfoConstraint_pi2}(f)] drives the dynamics into the mixed regime, where long-range transport is suppressed and a weak opposite directional asymmetry emerges. In this regime, strong quasiperiodic modulation produces a substantial fraction of localized bulk eigenstates ($0 < D_2 < 1$) that trap weight near the center and hinder spreading across the chain, causing the peak curves at $x = 10$ and $x = 40$ to sit noticeably lower in Fig.~\ref{fig:LiuChen_InfoConstraint_pi2}(e). At the same time, because the remaining skin modes in this mixed state accumulate slightly toward the right edge ($j = L$) - opposite to the left-edge NHSE at $\lambda = 0.0$ - the right-side site $x = 40$ reaches a slightly higher peak than $x = 10$ in Fig.~\ref{fig:LiuChen_InfoConstraint_pi2}(e), giving Fig.~\ref{fig:LiuChen_InfoConstraint_pi2}(f) a gentle rightward tilt opposite to the leftward bias in Fig.~\ref{fig:LiuChen_InfoConstraint_pi2}(b) for both $\alpha_z = 0$ and $\alpha_z = 1.0$. Overall, Fig.~\ref{fig:LiuChen_InfoConstraint_pi2} demonstrates that local reservoir phase engineering provides continuous control over open-system transport, tuning the dynamics from strong left-directed chiral damping ($\lambda = 0$), through symmetric low-loss bidirectional spreading ($\lambda \approx 2.4$), to attenuated spreading with a weak right-directed bias in the mixed phase ($\lambda = 5.0$).
% =====================================================================
\section{Conclusion}
\label{sec:conclusion}
% =====================================================================

In summary, we have investigated the spectral topology, anti-$\mathcal{PT}$ symmetry breaking, finite-size localization scaling, and real-time damping dynamics of an open one-dimensional spin--orbit-coupled Su--Schrieffer--Heeger chain governed by the Lindblad master equation. By deriving the single-particle damping matrix $X$ in both open-boundary and supercell Bloch representations, we demonstrated that simple local single-particle loss and gain channels map the open-system dynamics onto a generalized dimerized Aubry--Andr\'e--Harper model without requiring any explicit onsite quasiperiodic potential in the model. Instead, quasiperiodicity enters purely through a spatially modulated intracell hopping phase ($\phi+\lambda_j$) imprinted by the local reservoirs, interfering with coherent tunneling to generate tunable nonreciprocal hopping asymmetry.

Through combined complex spectral analysis, $\mathrm{MIPR}$ finite-size scaling, and real-time covariance propagation, we uncovered how the static gauge phase $\phi$, the quasiperiodic modulation strength $\lambda$, and the Rashba spin--orbit coupling $\alpha_z$ jointly govern the competition between boundary skin accumulation, bulk delocalization, and directional information transport. Tuning $\phi$ controls both the symmetry and directionality of the damping spectrum, as shifting $\phi$ by $\pi$ reverses the nonreciprocal hopping asymmetry and switches the non-Hermitian skin accumulation between opposite boundaries (from the left edge at $\phi=\pi/4$ to the right edge at $\phi=5\pi/4$), whereas tuning to $\phi=\pi/2$ at $\lambda=0$ restores anti-$\mathcal{PT}$ symmetry, pinning all eigenstates to a uniform decay rate ($\mathrm{Re}(E_n^{\mathrm{OBC}})=-\gamma/2$) alongside protected topological zero-energy edge modes. Introducing quasiperiodic phase modulation $\lambda$ breaks anti-$\mathcal{PT}$ symmetry and drives a universal insulator--metal--mixed crossover governed analytically by the zeroth-order Bessel harmonic $J_0(\lambda)\sin\phi$. Specifically, the system evolves from $L$-independent exponential boundary skin modes ($D_2\to 0$) exhibiting strong left-directed chiral damping and an active information constraint at $\lambda=0$, across the Bessel-zero point-gap collapse at $J_0(\lambda)=0$ ($\lambda\approx 2.4$) - where the OBC and PBC spectra coincide to confirm the absence of the skin effect - into a delocalized metallic regime ($D_2\to 1$) in which the information constraint is lifted ($I_C\to 1$) and wave packets spread symmetrically with minimal attenuation, and finally into a scale-free localized mixed regime ($0<D_2<1$) at strong modulation ($\lambda=5.0$) where residual right-edge skin accumulation reverses the weak directional bias, producing steep left-tail attenuation alongside gentler rightward spreading. Remarkably, finite Rashba spin--orbit coupling ($\alpha_z=1.0$) preserves unmodulated anti-$\mathcal{PT}$ symmetry at $\phi=\pi/2$ and splits the periodic-boundary point gap into disconnected subloops separated by a line gap while retaining the entire open-boundary localization and dynamical sequence. These findings establish reservoir-phase-modulated spin--orbit lattices as a versatile, postselection-free platform for engineering non-Hermitian skin, metallic, and mixed localization phases as well as programmable directional signal transport in open quantum matter.
\begin{acknowledgments}
Computational resources provided by the host institutions are gratefully acknowledged.
\end{acknowledgments}

\appendix
\section{Point-to-Line Gap Transition and Invariant Non-Hermitian Skin Localization under Rashba SOC}
\label{app:soc_point_to_line}

In the clean limit ($\lambda=0$) at $\phi=\pi/2$, the nonreciprocal intracell couplings reduce to purely real asymmetric hopping amplitudes,
\begin{equation}
    \tilde{t}_1 = t_1 + \frac{\gamma}{2}, \qquad 
    \tilde{t}_1' = t_1 - \frac{\gamma}{2}.
    \label{eq:app_t1_eff}
\end{equation}
Shifting out the uniform background dissipation via $H_{\mathrm{eff}}(k) = -i\bigl(X(k) + \frac{\gamma}{2}\mathbb{I}_{4}\bigr)$, the $4\times 4$ Bloch matrix takes the chiral off-diagonal form
\begin{equation}
    H_{\mathrm{eff}}(k) = \begin{pmatrix} 0 & Q(k) \\ Q'(k) & 0 \end{pmatrix},
    \label{eq:app_Heff}
\end{equation}
where the $2\times 2$ inter-sublattice blocks in spin space are given by
\begin{align}
    Q(k)  &= \tilde{t}_1 \mathbb{I}_2 + (t_2 \mathbb{I}_2 + \mathbf{s}^{\dagger}) e^{-ik}, \\
    Q'(k) &= \tilde{t}_1' \mathbb{I}_2 + (t_2 \mathbb{I}_2 + \mathbf{s}) e^{+ik},
\end{align}
with $\mathbf{s} = -i\alpha_z \sigma_y$.

Diagonalizing $\mathbf{s}$ in the $\sigma_y = \pm 1$ spin eigenbasis decouples $H_{\mathrm{eff}}(k)$ into two independent spin sectors labeled by $s = \pm 1$, whose eigenvalues $E_s(k)$ satisfy
\begin{align}
    E_s^2(k) &= \left[\tilde{t}_1 + (t_2 + is\alpha_z)e^{-ik}\right]
                \left[\tilde{t}_1' + (t_2 - is\alpha_z)e^{+ik}\right] \nonumber \\
             &= \left(t_1^2 - \frac{\gamma^2}{4} + t_2^2 + \alpha_z^2\right)
                + \tilde{t}_1 (t_2 - is\alpha_z)e^{ik} \nonumber \\
             &\quad + \tilde{t}_1' (t_2 + is\alpha_z)e^{-ik}.
    \label{eq:app_spectrum_pi2}
\end{align}
\begin{figure}[t]
    \centering
    \includegraphics[width=\columnwidth]{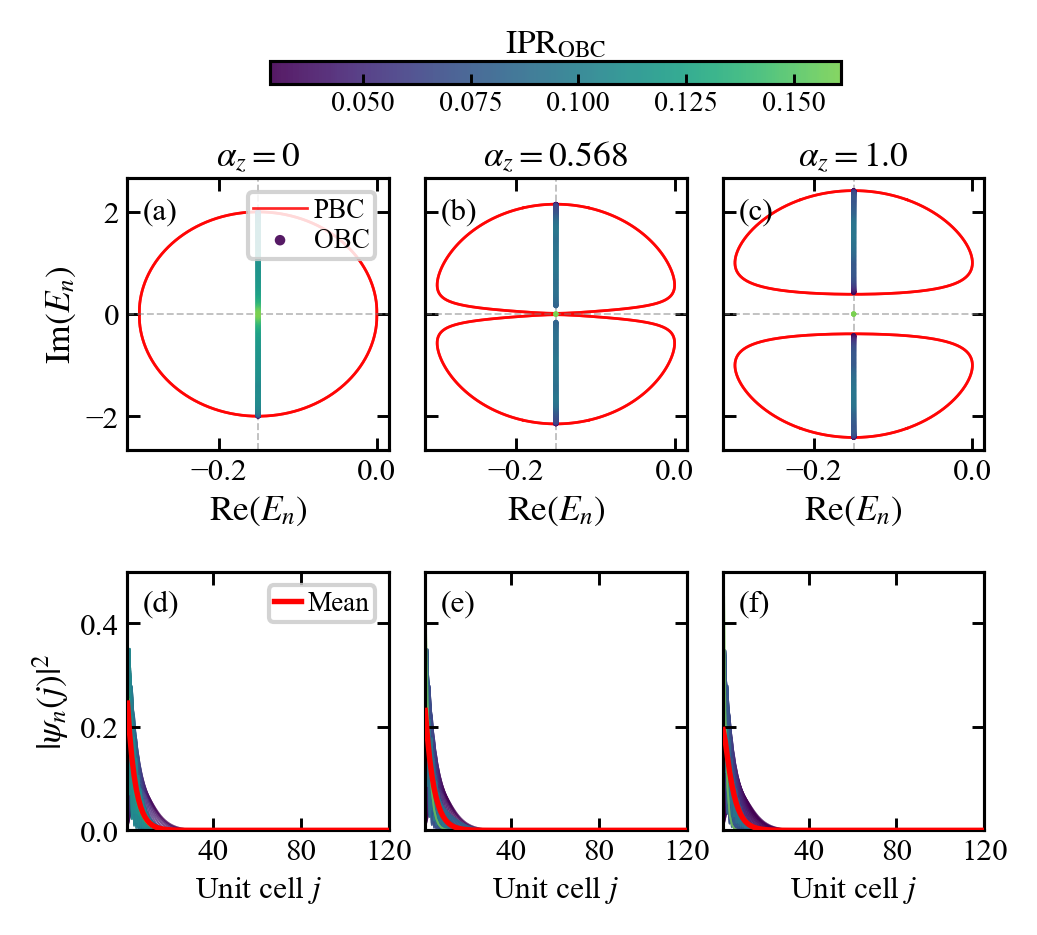}
    \caption{(a)--(c) Complex PBC spectra (red solid curves) and OBC spectra colored by $\mathrm{IPR}_{\mathrm{OBC}}$ (points) in the clean limit ($\lambda=0$, $\phi=\pi/2$) across the point-to-line gap transition for (a) $\alpha_z=0.0$ (single central point-gap loop), (b) $\alpha_z = \alpha_z^{(c)} \approx 0.568$ (gap-closing threshold), and (c) $\alpha_z=1.0$ (two disconnected lobes separated by a line gap). (d)--(f) Corresponding OBC spatial probability distributions $|\psi_n(j)|^2$ and their ensemble mean (red solid curve) for $L=120$, confirming that left-boundary skin localization persists. Other parameters match Fig.~\ref{fig:pi2_soc_0}.}
    \label{fig:app_soc_transition}
\end{figure}
For $\alpha_z < \alpha_z^{(c)}$, the origin $E=0$ lies inside the periodic-boundary-condition (PBC) spectral loop, forming a single central point gap. As $\alpha_z$ increases, the central loop pinches off at $E_s^2(k)=0$ when the renormalized intercell hopping magnitude matches the larger intracell coupling, $\sqrt{t_2^2 + \alpha_z^2} = \tilde{t}_1 = t_1 + \gamma/2$. For $t_1 = t_2 = 1.0$ and $\gamma = 0.3$ (matching Fig.~\ref{fig:pi2_soc_0}), this yields the exact critical Rashba coupling
\begin{equation}
    \alpha_z^{(c)} = \sqrt{\left(t_1 + \frac{\gamma}{2}\right)^2 - t_2^2}
    = \sqrt{1.15^2 - 1} \approx 0.568.
    \label{eq:app_az_critical}
\end{equation}
For $\alpha_z > \alpha_z^{(c)}$, the central point gap closes and splits into two disconnected spectral lobes separated by a line gap across $\mathrm{Re}(E)=0$, as shown in Fig.~\ref{fig:app_soc_transition}.

Crucially, opening this line gap does not suppress the non-Hermitian skin effect (NHSE). Within each decoupled sector $s = \pm 1$, the non-Bloch generalized Brillouin zone (GBZ) radius $|\beta|$ is governed by the ratio of left- to right-directed couplings,
\begin{equation}
\begin{split}
|\beta| &= \sqrt{\left|\frac{\tilde{t}_1' (t_2 + is\alpha_z)}{\tilde{t}_1 (t_2 - is\alpha_z)}\right|} \\
&= \sqrt{\frac{\left|t_1 - \gamma/2\right|\sqrt{t_2^2 + \alpha_z^2}}{\left|t_1 + \gamma/2\right|\sqrt{t_2^2 + \alpha_z^2}}} \\
&= \sqrt{\frac{t_1 - \gamma/2}{t_1 + \gamma/2}}.
\end{split}
\label{eq:app_gbz}
\end{equation}

Because the Rashba renormalization factor $\sqrt{t_2^2 + \alpha_z^2}$ cancels identically between the numerator and denominator, $|\beta| = \sqrt{0.85/1.15} \approx 0.860 < 1$ remains invariant under $\alpha_z$. Consequently, all open-boundary-condition (OBC) eigenstates remain exponentially localized at the left boundary with an unchanged inverse skin localization length $\xi_{\mathrm{NHSE}}^{-1} = -\ln|\beta| \approx 0.151$, rather than destroying the NHSE, $\alpha_z > \alpha_z^{(c)}$ splits the single central PBC point-gap loop into two separate lobes separated by a line gap, each enclosing a nonzero interior area around its respective OBC spectral arc.


\begin{thebibliography}{99}

\bibitem{breuer2002theory}
H.-P. Breuer and F. Petruccione, \textit{The Theory of Open Quantum Systems} (Oxford University Press, New York, 2002).



\bibitem{ashida2020nonhermitian}
Y. Ashida, Z. Gong, and M. Ueda, Non-Hermitian physics, Adv. Phys. \textbf{69}, 249 (2020).

\bibitem{bergholtz2021exceptional}
E. J. Bergholtz, J. C. Budich, and F. K. Kunst, Exceptional topology of non-Hermitian systems, Rev. Mod. Phys. \textbf{93}, 015005 (2021).

\bibitem{roy_open1} D. K. Sambhare, K. Roy, and S. Basu, Phase-Tunable Liouvillian Topology: Dual Winding Structures and Skin Effects, arXiv:2611.01110.

\bibitem{lindblad1976generators}
G. Lindblad, On the generators of quantum dynamical semigroups, Commun. Math. Phys. \textbf{48}, 119 (1976).

\bibitem{gorini1976completely}
V. Gorini, A. Kossakowski, and E. C. G. Sudarshan, Completely positive dynamical semigroups of $N$-level systems, J. Math. Phys. \textbf{17}, 821 (1976).

\bibitem{kraus2008preparation}
B. Kraus, H. P. B\"uchler, S. Diehl, A. Kantian, A. Micheli, and P. Zoller, Preparation of entangled states by quantum Markov processes, Phys. Rev. A \textbf{78}, 042307 (2008).

\bibitem{hatano1997vortex}
N. Hatano and D. R. Nelson, Vortex pinning and non-Hermitian quantum mechanics, Phys. Rev. B \textbf{56}, 8651 (1997).

\bibitem{shen2018topological}
H. Shen, B. Zhen, and L. Fu, Topological Band Theory for Non-Hermitian Hamiltonians, Phys. Rev. Lett. \textbf{120}, 146402 (2018).

\bibitem{gong2018topological}
Z. Gong, Y. Ashida, K. Kawabata, K. Takasan, S. Higashikawa, and M. Ueda, Topological Phases of Non-Hermitian Systems, Phys. Rev. X \textbf{8}, 031079 (2018).

\bibitem{kawabata2019symmetry}
K. Kawabata, K. Shiozaki, M. Ueda, and M. Sato, Symmetry and Topology in Non-Hermitian Physics, Phys. Rev. X \textbf{9}, 041015 (2019).

\bibitem{michishita2020equivalence}
Y. Michishita and R. Peters, Equivalence of the Effective Non-Hermitian Hamiltonians in the Context of Open Quantum Systems and Strongly Correlated Electron Systems, Phys. Rev. Lett. \textbf{124}, 196401 (2020).

\bibitem{kawabata2019classification}
K. Kawabata, T. Bessho, and M. Sato, Classification of Exceptional Points and Non-Hermitian Topological Semimetals, Phys. Rev. Lett. \textbf{123}, 066405 (2019).

\bibitem{lee2016anomalous}
T. E. Lee, Anomalous Edge State in a Non-Hermitian Lattice, Phys. Rev. Lett. \textbf{116}, 133903 (2016).

\bibitem{kunst2018biorthogonal}
F. K. Kunst, E. Edvardsson, J. C. Budich, and E. J. Bergholtz, Biorthogonal Bulk-Boundary Correspondence in Non-Hermitian Systems, Phys. Rev. Lett. \textbf{121}, 026808 (2018).

\bibitem{yao2018edge}
S. Yao and Z. Wang, Edge States and Topological Invariants of Non-Hermitian Systems, Phys. Rev. Lett. \textbf{121}, 086803 (2018).

\bibitem{yao2018chern}
S. Yao, F. Song, and Z. Wang, Non-Hermitian Chern Bands, Phys. Rev. Lett. \textbf{121}, 136802 (2018).

\bibitem{okuma2020topological}
N. Okuma, K. Kawabata, K. Shiozaki, and M. Sato, Topological Origin of Non-Hermitian Skin Effects, Phys. Rev. Lett. \textbf{124}, 086801 (2020).

\bibitem{borgnia2020nonhermitian}
D. S. Borgnia, A. J. Kruchkov, and R.-J. Slager, Non-Hermitian Boundary Modes and Topology, Phys. Rev. Lett. \textbf{124}, 056802 (2020).

\bibitem{lee2019anatomy}
C. H. Lee and R. Thomale, Anatomy of skin modes and topology in non-Hermitian systems, Phys. Rev. B \textbf{99}, 201103(R) (2019).

\bibitem{zhang2022review}
X. Zhang, T. Zhang, M.-H. Lu, and Y.-F. Chen, A review on non-Hermitian skin effect, Adv. Phys.: X \textbf{7}, 2109431 (2022).

\bibitem{roy_se1} K. Roy, K. Gogoi, and S. Basu, Topological characterization of a non-Hermitian ladder via Floquet non-Bloch theory, Phys. Rev. B \textbf{111}, 115424 (2025).

\bibitem{roy_se2} K. Roy, D. Halder, K. Gogoi, B. Tanatar, and S. Basu, Floquet non-Bloch formalism for a non-Hermitian ladder: From theoretical framework to topolectrical circuits, Phys. Rev. Research \textbf{7}, 043331 (2025).

\bibitem{roy_se3} K. Roy, L. Kalita, B. Tanatar, and S. Basu, Floquet generation of hybrid-order topology and $\mathbb{Z}_2$-like bipolar localization, Phys. Rev. Research \textbf{8}, 043094 (2026).


\bibitem{ashida2017parity}
Y. Ashida, S. Furukawa, and M. Ueda, Parity-time-symmetric quantum critical phenomena, Nat. Commun. \textbf{8}, 15791 (2017).

\bibitem{nakagawa2018nonhermitian}
M. Nakagawa, N. Kawakami, and M. Ueda, Non-Hermitian Kondo Effect in Ultracold Alkaline-Earth Atoms, Phys. Rev. Lett. \textbf{121}, 203001 (2018).

\bibitem{yamamoto2019theory}
K. Yamamoto, M. Nakagawa, K. Adachi, K. Takasan, M. Ueda, and N. Kawakami, Theory of Non-Hermitian Fermionic Superfluidity with a Complex-Valued Interaction, Phys. Rev. Lett. \textbf{123}, 123601 (2019).

\bibitem{lin2011unidirectional}
Z. Lin, H. Ramezani, T. Eichelkraut, T. Kottos, H. Cao, and D. N. Christodoulides, Unidirectional Invisibility Induced by $\mathcal{PT}$-Symmetric Periodic Structures, Phys. Rev. Lett. \textbf{106}, 213901 (2011).

\bibitem{regensburger2012parity}
A. Regensburger, C. Bersch, M.-A. Miri, G. Onishchukov, D. N. Christodoulides, and U. Peschel, Parity-time synthetic photonic lattices, Nature (London) \textbf{488}, 167 (2012).

\bibitem{feng2014singlemode}
L. Feng, Z. J. Wong, R.-M. Ma, Y. Wang, and X. Zhang, Single-mode laser by parity-time symmetry breaking, Science \textbf{346}, 972 (2014).

\bibitem{doppler2016dynamically}
J. Doppler, A. A. Mailybaev, J. B\"ohm, U. Kuhl, A. Girschik, F. Libisch, T. J. Milburn, P. Rabl, N. Moiseyev, and S. Rotter, Dynamically encircling an exceptional point for asymmetric mode switching, Nature (London) \textbf{537}, 76 (2016).

\bibitem{peng2014parity}
B. Peng, \c{S}. K. \"Ozdemir, F. Lei, F. Monifi, M. Gianfreda, G. L. Long, S. Fan, F. Nori, C. M. Bender, and L. Yang, Parity-time-symmetric whispering-gallery microcavities, Nat. Phys. \textbf{10}, 394 (2014).

\bibitem{xu2016topological}
H. Xu, D. Mason, L. Jiang, and J. Harris, Topological energy transfer in an optomechanical system with exceptional points, Nature (London) \textbf{537}, 80 (2016).

\bibitem{wiersig2014enhancing}
J. Wiersig, Enhancing the Sensitivity of Frequency and Energy Splitting Detection by Using Exceptional Points: Application to Microcavity Sensors for Single-Particle Detection, Phys. Rev. Lett. \textbf{112}, 203901 (2014).

\bibitem{chen2017exceptional}
W. Chen, \c{S}. K. \"Ozdemir, G. Zhao, J. Wiersig, and L. Yang, Exceptional points enhance sensing in an optical microcavity, Nature (London) \textbf{548}, 192 (2017).

\bibitem{hodaei2017enhanced}
H. Hodaei, A. U. Hassan, S. Wittek, H. Garcia-Gracia, R. El-Ganainy, D. N. Christodoulides, and M. Khajavikhan, Enhanced sensitivity at higher-order exceptional points, Nature (London) \textbf{548}, 187 (2017).

\bibitem{xiao2020observation}
L. Xiao, T. Deng, K. Wang, G. Zhu, Z. Wang, W. Yi, and P. Xue, Observation of non-Hermitian bulk-boundary correspondence in quantum dynamics, Nat. Phys. \textbf{16}, 761 (2020).

\bibitem{xiao2021observation}
L. Xiao, T. Deng, K. Wang, Z. Wang, W. Yi, and P. Xue, Observation of Non-Bloch Parity-Time Symmetry and Exceptional Points, Phys. Rev. Lett. \textbf{126}, 230402 (2021).

\bibitem{song2019nonhermitian}
F. Song, S. Yao, and Z. Wang, Non-Hermitian Skin Effect and Chiral Damping in Open Quantum Systems, Phys. Rev. Lett. \textbf{123}, 170401 (2019).

\bibitem{prosen2008third}
T. Prosen, Third quantization: A general method to solve master equations for quadratic open Fermi systems, New J. Phys. \textbf{10}, 043026 (2008).

\bibitem{he2022damping}
P. He, Y.-G. Liu, J.-T. Wang, and S.-L. Zhu, Damping transition in an open generalized Aubry-Andr\'e-Harper model, Phys. Rev. A \textbf{105}, 023311 (2022).

\bibitem{yang2022liouvillian}
F. Yang, Q.-D. Jiang, and E. J. Bergholtz, Liouvillian skin effect in an exactly solvable model, Phys. Rev. Research \textbf{4}, 023160 (2022).

\bibitem{haga2021liouvillian}
T. Haga, M. Nakagawa, R. Hamazaki, and M. Ueda, Liouvillian Skin Effect: Slowing Down of Relaxation Processes without Gap Closing, Phys. Rev. Lett. \textbf{127}, 070402 (2021).

\bibitem{lee2019topological}
J. Y. Lee, J. Ahn, H. Zhou, and A. Vishwanath, Topological Correspondence between Hermitian and Non-Hermitian Systems: Anomalous Dynamics, Phys. Rev. Lett. \textbf{123}, 206404 (2019).

\bibitem{hegde2023edge}
S. S. Hegde, T. Ehmcke, and T. Meng, Edge-Selective Extremal Damping from Topological Heritage of Dissipative Chern Insulators, Phys. Rev. Lett. \textbf{131}, 256601 (2023).

\bibitem{bpena2025entanglement}
P. B-Pena, R. Hanai, T. Mori, and H. Hayakawa, Entanglement spectrum dynamics as a probe for non-Hermitian bulk-boundary correspondence in systems with periodic boundaries, Phys. Rev. B \textbf{111}, L140303 (2025).

\bibitem{yokomizo2019nonbloch}
K. Yokomizo and S. Murakami, Non-Bloch Band Theory of Non-Hermitian Systems, Phys. Rev. Lett. \textbf{123}, 066404 (2019).

\bibitem{zhang2020correspondence}
K. Zhang, Z. Yang, and C. Fang, Correspondence between Winding Numbers and Skin Modes in Non-Hermitian Systems, Phys. Rev. Lett. \textbf{125}, 126402 (2020).

\bibitem{liu2020helical}
C.-H. Liu, K. Zhang, Z. Yang, and S. Chen, Helical damping and dynamical critical skin effect in open quantum systems, Phys. Rev. Research \textbf{2}, 043167 (2020).



\bibitem{liu2021information}
C.-H. Liu and S. Chen, Information constraint in open quantum systems, Phys. Rev. B \textbf{104}, 174305 (2021).

\bibitem{gou2020tunable}
W. Gou, T. Chen, D. Xie, T. Xiao, T.-S. Deng, B. Gadway, W. Yi, and B. Yan, Tunable Nonreciprocal Quantum Transport through a Dissipative Aharonov-Bohm Ring in Ultracold Atoms, Phys. Rev. Lett. \textbf{124}, 070402 (2020).

\bibitem{anderson1958absence}
P. W. Anderson, Absence of diffusion in certain random lattices, Phys. Rev. \textbf{109}, 1492 (1958).

\bibitem{abrahams1979scaling}
E. Abrahams, P. W. Anderson, D. C. Licciardello, and T. V. Ramakrishnan, Scaling Theory of Localization: Absence of Quantum Diffusion in Two Dimensions, Phys. Rev. Lett. \textbf{42}, 673 (1979).

\bibitem{roati2008anderson}
G. Roati, C. D'Errico, L. Fallani, M. Fattori, C. Fort, M. Zaccanti, G. Modugno, M. Modugno, and M. Inguscio, Anderson localization of a non-interacting Bose-Einstein condensate, Nature (London) \textbf{453}, 895 (2008).

\bibitem{harper1955single}
P. G. Harper, Single band motion of conduction electrons in a uniform magnetic field, Proc. Phys. Soc. A \textbf{68}, 874 (1955).

\bibitem{aubry1980analyticity}
S. Aubry and G. Andr\'e, Analyticity breaking and Anderson localization in incommensurate lattices, Ann. Isr. Phys. Soc. \textbf{3}, 133 (1980).

\bibitem{hofstadter1976energy}
D. R. Hofstadter, Energy levels and wave functions of Bloch electrons in rational and irrational magnetic fields, Phys. Rev. B \textbf{14}, 2239 (1976).

\bibitem{jitomirskaya1999metal}
S. Y. Jitomirskaya, Metal-insulator transition for the almost Mathieu operator, Ann. Math. \textbf{150}, 1159 (1999).

\bibitem{ganeshan2013topological}
S. Ganeshan, K. Sun, and S. Das Sarma, Topological Zero-Energy Modes in Gapless Commensurate Aubry-Andr\'e-Harper Models, Phys. Rev. Lett. \textbf{110}, 180403 (2013).

\bibitem{meier2018observation}
E. J. Meier, F. A. An, A. Dauphin, M. Maffei, P. Massignan, T. L. Hughes, and B. Gadway, Observation of the topological Anderson insulator in disordered atomic wires, Science \textbf{362}, 929 (2018).

\bibitem{xiao2021scibull}
T. Xiao, D. Xie, Z. Dong, T. Chen, W. Yi, and B. Yan, Observation of topological phase with critical localization in a quasi-periodic lattice, Sci. Bull. \textbf{66}, 2175 (2021).

\bibitem{hatano1996localization}
N. Hatano and D. R. Nelson, Localization Transitions in Non-Hermitian Quantum Mechanics, Phys. Rev. Lett. \textbf{77}, 570 (1996).

\bibitem{hamazaki2019nonhermitian}
R. Hamazaki, K. Kawabata, and M. Ueda, Non-Hermitian Many-Body Localization, Phys. Rev. Lett. \textbf{123}, 090603 (2019).

\bibitem{jiang2019interplay}
H. Jiang, L.-J. Lang, C. Yang, S.-L. Zhu, and S. Chen, Interplay of non-Hermitian skin effects and Anderson localization in non-reciprocal quasiperiodic lattices, Phys. Rev. B \textbf{100}, 054301 (2019).

\bibitem{longhi2019topological}
S. Longhi, Topological Phase Transition in Non-Hermitian Quasicrystals, Phys. Rev. Lett. \textbf{122}, 237601 (2019).

\bibitem{liu2020nonhermitian}
Y. Liu, X.-P. Jiang, J. Cao, and S. Chen, Non-Hermitian mobility edges in one-dimensional quasicrystals with parity-time symmetry, Phys. Rev. B \textbf{101}, 174205 (2020).

\bibitem{zhang2020skin}
D.-W. Zhang, Y.-L. Chen, G.-Q. Zhang, L.-J. Lang, Z. Li, and S.-L. Zhu, Skin superfluid, topological Mott insulators, and asymmetric dynamics in an interacting non-Hermitian Aubry-Andr\'e-Harper model, Phys. Rev. B \textbf{101}, 235150 (2020).

\bibitem{tang2021localization}
L.-Z. Tang, G.-Q. Zhang, L.-F. Zhang, and D.-W. Zhang, Localization and topological transitions in non-Hermitian quasiperiodic lattices, Phys. Rev. A \textbf{103}, 033325 (2021).

\bibitem{longhi2021phase}
S. Longhi, Phase transitions in a non-Hermitian Aubry-Andr\'e-Harper model, Phys. Rev. B \textbf{103}, 054203 (2021).

\bibitem{zeng2020winding}
Q.-B. Zeng and Y. Xu, Winding numbers and generalized mobility edges in non-Hermitian systems, Phys. Rev. Research \textbf{2}, 033052 (2020).

\bibitem{zeng2020topological}
Q.-B. Zeng, Y.-B. Yang, and Y. Xu, Topological phases in non-Hermitian Aubry-Andr\'e-Harper models, Phys. Rev. B \textbf{101}, 020201(R) (2020).

\bibitem{liu2021localization}
Y. Liu, Q. Zhou, and S. Chen, Localization transition, spectrum structure, and winding numbers for one-dimensional non-Hermitian quasicrystals, Phys. Rev. B \textbf{104}, 024201 (2021).

\bibitem{zhang2020scichina}
D.-W. Zhang, L.-Z. Tang, L.-J. Lang, H. Yan, and S.-L. Zhu, Non-Hermitian topological Anderson insulators, Sci. China: Phys., Mech. Astron. \textbf{63}, 267062 (2020).

\bibitem{kawabata2021nonunitary}
K. Kawabata and S. Ryu, Nonunitary Scaling Theory of Non-Hermitian Localization, Phys. Rev. Lett. \textbf{126}, 166801 (2021).

\bibitem{longhi2019optlett}
S. Longhi, Non-Bloch $\mathcal{PT}$ symmetry breaking in non-Hermitian photonic quantum walks, Opt. Lett. \textbf{44}, 5804 (2019).

\bibitem{longhi2019probing}
S. Longhi, Probing non-Hermitian skin effect and non-Bloch phase transitions, Phys. Rev. Research \textbf{1}, 023013 (2019).

\bibitem{li2020critical}
L. Li, C. H. Lee, S. Mu, and J. Gong, Critical non-Hermitian skin effect, Nat. Commun. \textbf{11}, 5491 (2020).

\bibitem{roy2026controlling}
K. Roy, S. Shahab, and S. Basu, Controlling dissipative topology through Floquet driving: From transient diagnostics to boundary-state isolation, Phys. Rev. B \textbf{114}, 305416 (2026).

\bibitem{li2020topological}
L. Li, C. H. Lee, and J. Gong, Topological Switch for Non-Hermitian Skin Effect in Cold-Atom Systems with Loss, Phys. Rev. Lett. \textbf{124}, 250402 (2020).

\bibitem{weidemann2020topological}
S. Weidemann, M. Kremer, T. Helbig, T. Hofmann, A. Stegmaier, M. Greiter, R. Thomale, and A. Szameit, Topological funneling of light, Science \textbf{368}, 311 (2020).

\bibitem{manchon2015new}
A. Manchon, H. C. Koo, J. Nitta, S. M. Frolov, and R. A. Duine, New perspectives for Rashba spin-orbit coupling, Nat. Mater. \textbf{14}, 871 (2015).

\bibitem{bahari2016zeeman}
M. Bahari and M. V. Hosseini, Zeeman-field-induced nontrivial topological phases in a one-dimensional spin-orbit-coupled dimerized lattice, Phys. Rev. B \textbf{94}, 125119 (2016).

\bibitem{lieu2018topological}
S. Lieu, Topological symmetry classes for non-Hermitian models and connections to the Hermitian counterpart, Phys. Rev. B \textbf{98}, 115135 (2018).

\bibitem{yin2018geometrical}
C. Yin, H. Jiang, L. Li, R. L\"u, and S. Chen, Geometrical meaning of winding number and its characterization of topological phases in one-dimensional chiral non-Hermitian systems, Phys. Rev. A \textbf{97}, 052115 (2018).

\bibitem{roy2025aperiodic}
S. Roy and J. Gong, Aperiodic dissipation as a mechanism for steady-state localization, Phys. Rev. B \textbf{112}, 155409 (2025).
\bibitem{roy2021reentrant}
S. Roy, T. Mishra, B. Tanatar, and S. Basu, Reentrant localization transition in a quasiperiodic chain, Phys. Rev. Lett. \textbf{126}, 106803 (2021).
\end{thebibliography}
\end{document}